\documentclass[10pt,twocolumn,letterpaper]{article}
\usepackage[letterpaper,left=.73in,right=.73in,top=.61in,bottom=.67in,columnsep=.24in,footskip=.34in]{geometry}
\usepackage{graphicx,booktabs,amsmath,microtype,caption,enumitem}
\usepackage[T1]{fontenc}
\usepackage{times,xcolor}
\usepackage[hidelinks]{hyperref}
\hypersetup{pdftitle={SpectraSim: Characterizing and Modeling Modern GPU Ray-Tracing Architectures},pdfauthor={Wenbin Liao, Zengshi Wang, Zhuoyuan Yang, Chao Fu, Jun Han},pdfsubject={GPU ray-tracing microarchitecture}}
\setlist[itemize]{leftmargin=1.05em,labelsep=.45em,itemsep=2pt,topsep=3pt,parsep=0pt,partopsep=0pt}
\graphicspath{{figures/}}
\newcommand{\sect}[2]{\par\addvspace{9pt}\pdfbookmark[1]{#1 #2}{s#1}\noindent{\fontsize{12}{14}\selectfont\bfseries #1\quad #2}\par\nobreak\vskip4pt\nobreak\ignorespaces}
\newcommand{\subh}[2]{\par\addvspace{7pt}\pdfbookmark[2]{#1 #2}{s#1}\noindent{\fontsize{10.5}{12}\selectfont\bfseries #1\quad #2}\par\nobreak\vskip3pt\nobreak\ignorespaces}
\newcommand{\lead}[1]{\noindent\textbf{#1.}\enspace\ignorespaces}
\newcommand{\fig}[2]{\begin{figure}[!htb]\centering\includegraphics[width=\linewidth]{#1}\caption{#2}\end{figure}}
\newcommand{\spread}[2]{\begin{figure*}[!t]\centering\includegraphics[width=\linewidth]{#1}\caption{#2}\end{figure*}}
\newcommand{\overviewfigure}{\spread{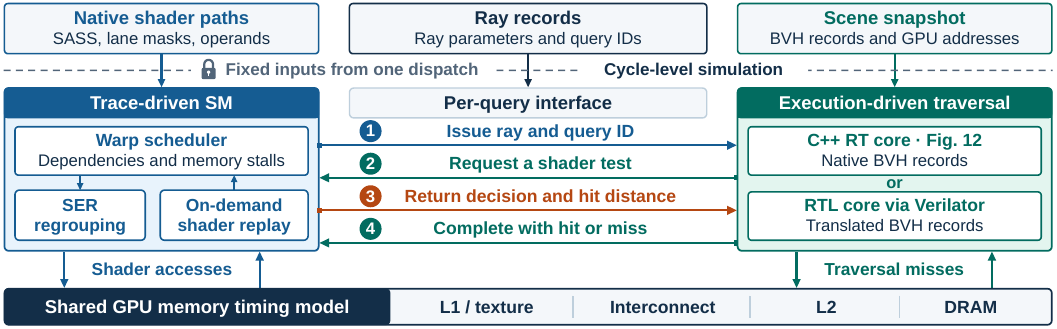}{\textbf{SpectraSim architecture.} The top row holds the captured inputs. After the SM issues a ray (1), traversal can request a shader test (2) and receive its result (3) repeatedly before returning a hit or miss (4). Each run uses one traversal backend.}}
\begin{document}
\twocolumn[{\centering
{\fontsize{18}{20.5}\selectfont\bfseries SpectraSim: Characterizing and Modeling Modern\\[2pt]GPU Ray-Tracing Architectures\par}
\vspace{7pt}{\fontsize{11}{13}\selectfont Wenbin Liao\quad Zengshi Wang\quad Zhuoyuan Yang\quad Chao Fu\quad Jun Han$^{*}$\par}
\vspace{2pt}
{\small Fudan University, Shanghai, China\par}
{\small \{wbliao24,zswang23,zhuoyuanyang22\}@m.fudan.edu.cn\quad \{cfu19,junhan\}@fudan.edu.cn\par}
{\footnotesize $^{*}$Corresponding author\par}
\vspace{10pt}}]

\lefthyphenmin=2\righthyphenmin=3
\pdfbookmark[1]{Abstract}{abs}

\begingroup
\fontsize{9.5}{11.2}\selectfont
\noindent\textbf{\textit{Abstract}---}%
Modern GPUs split ray tracing between programmable shaders and fixed-function traversal hardware, where APIs leave hit-feedback timing and internal resource sharing unspecified. We present a model-guided reverse-engineering framework that uses competing timing models to design paired probes, and apply it to build \textbf{SpectraSim}, a cycle-level microarchitectural simulator for the NVIDIA L40.\par
\vspace{2.5pt}\noindent
On the L40, our probes uncover grouped candidate delivery after a hit, asymmetric interference across paired SMs, TPC-shared 16-entry node and leaf L0 caches with clockwise Ring-NMRU replacement, 7-bit virtual-address XOR dual-L1 routing, requester-dependent opacity micromap reuse, and nonlinear live-state overheads in shader execution reordering. SpectraSim couples native SM89 shader replay with execution-driven traversal of GPU-built BVHs so reported hits prune pending work in closed loop.\par
\vspace{2.5pt}\noindent
On the procedural WKND scene, SpectraSim matches the exact hardware instance-test sequence for 3,883 of 4,096 rays, versus 2,096 for Vulkan-Sim 2.0. Across seven public LumiBench scenes ($64^2$--$256^2$), it achieves 100\% per-ray hit/miss agreement and 6.72\% warm dispatch-time MAPE on the six non-WKND scenes (9.54\% across all seven, versus 59.51\% and 53.89\% for L40-scaled Vulkan-Sim 2.0) while simulating 6--20$\times$ faster at $256^2$. It further achieves 10.68\% warm MAPE across 46 controlled configurations, lowers warm material-streaming MAPE from 49.85\% to 19.28\% via 48-slice 96\,MiB L2 modeling, and selects the faster design in two callback-tradeoff experiments where active-width tables reverse both decisions.\par
\endgroup

\sect{1}{Introduction}
Real-time rendering must update shadows, reflections, and indirect lighting within a tight frame budget. Ray tracing provides a common way to compute these effects. From a visible surface, the renderer traces rays to determine what lies along each direction. Even for a fixed ray count, the work required of the GPU depends on the geometry and materials those rays encounter~\cite{lumi}.

A GPU divides this work between programmable and fixed-function units. Modern NVIDIA GPUs use dedicated ray-tracing (RT) cores to traverse a bounding volume hierarchy (BVH) and test rays against boxes and triangles~\cite{ada,burgess}. Shaders on streaming multiprocessors (SMs) handle custom intersections and material decisions. Both units draw scene data from the memory system.

Architects need to predict the benefit of redistributing work or resources among these units. Increasing traversal throughput, for example, may leave more requests waiting for scene data. Simulation lets architects vary one design choice for the same scene and rays and observe how the bottleneck shifts.

This division of work changes across GPU generations. On Ada Lovelace, opacity micromaps (OMMs) let an RT core resolve some transparency tests with a data lookup, saving a shader invocation. Shader execution reordering (SER) can group invocations that follow similar paths into the same warp~\cite{ada,omm,ser}. Whether reduced divergence pays for regrouping depends in part on how much state must survive the reorder point.

\begin{table}[!b]
\centering
\caption{Modeling choices in ray-tracing simulators}
\label{tab:models}
\fontsize{8.4}{10.1}\selectfont
\setlength{\tabcolsep}{1.1pt}
\renewcommand{\arraystretch}{1.09}
\begin{tabular*}{\columnwidth}{@{\extracolsep{\fill}}llll@{}}
\toprule
\textbf{Component} & \textbf{Vulkan-Sim 2.0} & \textbf{Arches} & \textbf{SpectraSim} \\
\midrule
Instruction path & PTX translation & RISC-V & SASS replay \\
Ray source & Raygen shader & Ray buffer & Captured rays \\
BVH source & Software build & SBVH build & GPU snapshot \\
Procedural tests & Deferred & --- & In traversal \\
Query capacity & Per SM & Per RT core & Per SM pair \\
RT L0 / L1 routing & Private / issuer & Private / --- & TPC-shared / VA-XOR \\
OMM reads & --- & --- & Configurable \\
SER scope & --- & --- & Local / cross-SM \\
RTL co-simulation & --- & --- & Optional \\
\bottomrule
\end{tabular*}
\par\vspace{3pt}
\raggedright\fontsize{8}{9.6}\selectfont
Entries describe Vulkan-Sim~\cite{lumi,vulkan}, the RTX 2080 case study in Arches~\cite{arches}, and our L40 model. A dash denotes a mechanism not described in the cited configuration.
\end{table}

Existing simulators provide a starting point for studying these choices. Vulkan-Sim 2.0 couples programmable shaders with dedicated traversal hardware~\cite{lumi,vulkan}, and Arches supports a range of ray-tracing architectures~\cite{arches}. Table~\ref{tab:models} contrasts how these simulators model shader execution, BVH layout, hit feedback, and resource sharing. Deferring procedural tests until traversal ends, for example, prevents hits from pruning later work. Neither prior configuration describes the timing of OMM reads or SER. For SER, counting only the shading time after regrouping would omit the cost of moving state to form new warps.

Choosing a model for a commercial GPU requires distinguishing mechanisms that explain the same measured performance. Public documentation describes the roles of major hardware units, and graphics APIs specify query semantics~\cite{ada,rt}. These sources leave open which queries contend for the same resources. Private and shared query pools can yield the same throughput on one SM yet predict different benefits from redistributing work across SMs.

We propose a model-guided framework for reverse engineering GPU ray-tracing microarchitectures and use it to build \mbox{\textbf{SpectraSim}}, a microarchitectural simulator for the NVIDIA L40. \textbf{We choose experiments by asking where competing models predict different behavior.} Public documentation and prior research inform our initial timing model. Explicit assumptions about undocumented structures and parameters let us run it before the first measurement.

For example, we first measure each SM in isolation, then move competing work to test which SMs interfere. SpectraSim combines the inferred sharing scope with native shader replay and traversal of the GPU-built BVH. Traversal determines which candidates reach a shader. For the same shader invocations, we can restrict regrouping to each SM or let several SMs pool work through a shared queue.

We compare per-ray intersection sequences with hardware logs and dispatch times with separate, uninstrumented runs. Checking work and time separately exposes errors that can cancel in the total runtime.

We make three contributions.
\begin{itemize}
\item \textbf{Reverse-engineering framework.} We propose a model-guided framework that orders experiments by the controls they require, uses competing predictions to design paired probes, and refines structures and parameters against hardware observations. Each revision must also pass earlier probes.
\item \textbf{SpectraSim.} We develop an L40 simulator that couples native shader replay with traversal of GPU-built BVHs, the RT cache hierarchy, shared admission, OMMs, and SER. It achieves 10.68\% warm MAPE across 46 configurations in our in-house suite and, across seven public LumiBench scenes at three resolutions, achieves 100\% per-ray hit/miss agreement with 6.72\% warm MAPE on the six non-WKND scenes (9.54\% across all seven, 9.07\% base) while simulating 6--20$\times$ faster than L40-scaled Vulkan-Sim 2.0 at $256^2$.
\item \textbf{Architectural insights.} Box and triangle workloads running on paired SMs retain 96.7\% and 12.0\% of their solo query rates, and the asymmetry follows the workload when we swap SMs. We also establish grouped candidate delivery after a hit, TPC-shared 16-entry node and leaf L0 caches with clockwise Ring-NMRU replacement, 7-bit virtual-address XOR dual-L1 routing, requester-dependent OMM reuse, and nonlinear SER costs as live state grows.
\end{itemize}

\linespread{0.965}\selectfont
\sect{2}{Background and Motivation}
\subh{2.1}{Ray Tracing Fundamentals}
Ray tracing resolves visibility by searching for surfaces along a ray. The purpose of the query determines when the search can stop. For a shadow ray to a point light, any confirmed blocker suffices. For a mirror reflection, a \emph{closest-hit} query must find the nearest visible surface along the reflected ray~\cite{rt}. The search continues until it can rule out a closer hit.

\fig{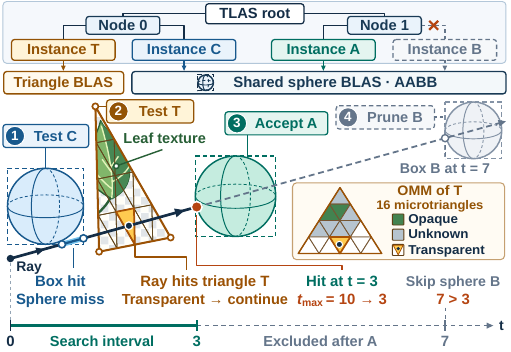}{\textbf{One possible traversal of a two-level hierarchy.} The ray misses sphere C and crosses a transparent part of triangle T. The highlighted microtriangle contains the intersection. Accepting A rules out the pending instance B.}
A bounding volume hierarchy (BVH) lets a ray skip an entire subtree when it misses the box enclosing that subtree. In Fig.~1, the top-level acceleration structure (TLAS) groups instances in world space. Each instance specifies a transform and refers to a bottom-level acceleration structure (BLAS) that organizes geometry in object space~\cite{rt}. C, A, and B place the same unit sphere at different positions and scales. Triangle T has its own BLAS.

We follow a closest-hit query in Fig.~1. The ray crosses the axis-aligned bounding box (AABB) of C, making C a \emph{candidate}. An exact test finds that the ray misses the sphere (step~1). At T, the ray does intersect the triangle (step~2). A texture defines the shape of a leaf on this triangle. The intersection falls on a transparent part of the texture, so the search continues.

The ray hits A at $t=3$ (step~3). Once accepted, A becomes the \emph{committed hit}, the closest accepted intersection so far. The search interval shrinks from $[0,10]$ to $[0,3]$. Since the ray would enter the box of B at $t=7$, traversal can \emph{prune} B if it is still pending (step~4). The work saved depends on when traversal applies the new bound.

\subh{2.2}{Modern GPU Ray-Tracing Architectures}
On NVIDIA GPUs, a shader running on a streaming multiprocessor (SM) starts the search. A dedicated RT core traverses the BVH and tests rays against boxes and triangles~\cite{ada}. Figure~2 follows the ray into C. The RT core reads TLAS nodes, uses C's instance transform to express the ray in object space, and follows the instance's reference to the sphere BLAS. A traversal stack holds pending branches so the search can resume after C.

\fig{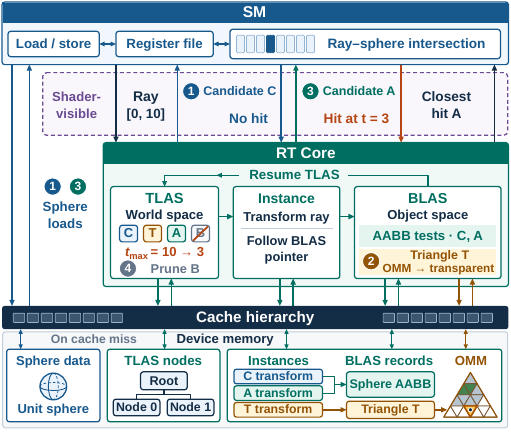}{\textbf{GPU execution of the ray in Fig.~1.} The dashed band marks shader-visible events. C and A share a BLAS but require separate sphere tests. The arrows show logical accesses, which may hit in the cache.}
For procedural geometry, the SM performs the exact test. A Vulkan ray-tracing pipeline invokes an intersection shader. An inline ray query instead exposes the candidate to the calling shader~\cite{rt}. In Fig.~2, that shader reads the sphere parameters and resumes the query without reporting a hit for C. When A reaches the shader, the same test on a differently transformed ray yields $t=3$.

Between C and A, the RT core encounters T. A ray-tracing pipeline can invoke an any-hit shader to sample the leaf texture. On Ada Lovelace, an opacity micromap (OMM) stores an opacity state for each small triangular region of T~\cite{ada,omm}. The RT core uses the intersection coordinates to look up the highlighted region in Fig.~1. Its transparent state lets traversal continue without involving the SM. An unknown state can still require a shader decision.

C and A refer to the same BLAS records, so the second visit may reuse data from the first. Other rays can also reuse those records or compete for access. Shader execution reordering (SER) lets a program regroup shader invocations~\cite{ser}, changing which requests overlap. Even when two executions perform the same tests, their memory and execution delays can differ.

\spread{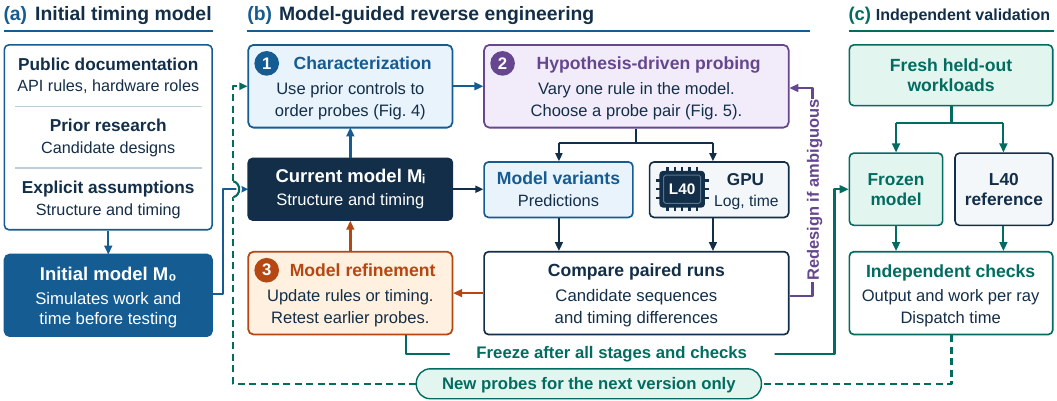}{\textbf{Model-guided reverse engineering.} The initial model runs before any measurement. Steps 1--3 select an experiment, distinguish hypotheses, and revise the model. The dashed path carries validation errors into probe design for the next version only.}

\subh{2.3}{Limitations of Existing Ray-Tracing Models}
Existing ray-tracing simulators capture the fundamental operations of hardware-accelerated ray tracing. However, their modeling abstractions can obscure important interactions among shader execution, traversal, and the memory hierarchy. These abstractions can affect both the amount of work generated during traversal and the cost of executing that work, potentially leading to inaccurate assessments of architectural optimizations. We identify three major limitations of existing ray-tracing models.

\lead{Limited Modeling of Shader--Traversal Feedback}
Vulkan-Sim 2.0 defers intersection shaders until traversal ends~\cite{lumi,vulkan}. In Fig.~1, a faster test of A still reports its hit too late to prune B. Translating Mesa's intermediate representation (NIR) to PTX may also change instruction dependencies and thus the estimated cost per test~\cite{lumi,accel}.

\lead{Uncertainty in Memory Access and Reuse}
Arches closely predicts RTX 2080 throughput but overestimates L2 hit rates for primary rays~\cite{arches}. Matching throughput alone thus tells us little about how many misses a larger L2 could eliminate.

\lead{Incomplete Modeling of Resource Sharing}
Table~\ref{tab:models} lists query limits per SM or RT core. Private and shared pools can yield the same single-SM throughput. A private pool misses cross-SM contention for slots and can understate the benefit of redistributing work.

\lead{Implications for Architectural Evaluation}
In our $64\times64$ rendering of LumiBench's \emph{Ray Tracing in One Weekend}~\cite{lumi}, Vulkan-Sim 2.0 and the L40 agree on all 4,096 pixels at eight bits per channel, yet the simulator invokes the intersection shader 31.7\% more often (10,603 vs.\ 8,051). The image hides the extra work, and the counts alone cannot distinguish the effects of BVH layout, visit order, and hit feedback timing.

\subh{2.4}{Towards Modeling Modern\texorpdfstring{\newline\hspace*{1.53em}}{ }Ray-Tracing Architectures}
Given the same scene and rays, we want to predict how a hardware change affects both the work generated and its cost. This requires knowing when hits prune traversal, where data can be reused, and which queries compete.

Vulkan exposes only part of this behavior~\cite{rt}. In Fig.~2, the shader logs neither T nor B. The RT core tested T but could prune B before entering its BLAS. Cache hits and resource conflicts also remain hidden.

We use controlled experiments on the NVIDIA L40 to infer these mechanisms, model them in SpectraSim, and compare predictions with hardware measurements. This poses three challenges.

\lead{C1. Isolating coupled effects}
Removing an object can change the BVH. Isolating hit feedback requires varying which candidate the shader accepts while preserving the tree and preceding visits.

\lead{C2. Distinguishing competing hypotheses}
Reuse and reduced contention can both shorten a query. To distinguish them, we need a test that separates their predictions, such as varying the preceding address at fixed load.

\lead{C3. Validating predictive accuracy}
Too many tests at too low a cost can yield the correct total time. Section~3 describes how to test mechanisms with new probes and evaluate the model on independent workloads.

\sect{3}{Model-Guided Microarchitectural\texorpdfstring{\newline\hspace*{1.5em}}{ }Reverse Engineering}
Reverse engineering a commercial GPU requires inferring its internal organization from a limited set of externally observable behaviors. This inference is complicated by interactions among architectural mechanisms and by the fact that different microarchitectures can produce similar observations.

\begingroup\interlinepenalty=10000 We propose a model-guided framework for reverse engineering and validating GPU ray-tracing microarchitectures. \textbf{We start with an executable timing model and use its predictions to design experiments that test its assumptions.} Each experiment constrains the choices we face in subsequent stages.\par\endgroup

\subh{3.1}{Framework Overview}
The initial model $M_0$ simulates queries and their timing before the first measurement (Fig.~3a). Vendor documentation and API specifications constrain unit responsibilities and hit semantics~\cite{ada,rt}. Prior work suggests candidate organizations~\cite{vulkan,arches}. We make explicit assumptions about undocumented pipeline structures, scheduling rules, capacities, and latencies. For example, assigning a private query pool to each SM lets the model predict when queries stall while leaving the scope of sharing open to experimental tests.

Each iteration starts from the current model $M_i$ (Fig.~3b). We choose a mechanism for which earlier tests have established the necessary controls. We vary one rule to create competing models, then design two probes that differ in one input condition and distinguish the models. We run the same probes on each variant and the L40 with matching timing boundaries.

If several explanations remain plausible, we redesign the probe. If none fits, we revisit the assumptions. A revision must explain both new and earlier observations before it guides the next iteration. We freeze the resulting model for independent validation (Fig.~3c).

\subh{3.2}{Dependency-Guided Characterization}
Adding rays changes both contention and opportunities for reuse. We order experiments by the controls needed to separate these effects (Fig.~4). Both branches require a reference for traversal work per ray and a measure of timing uncertainty.

\fig{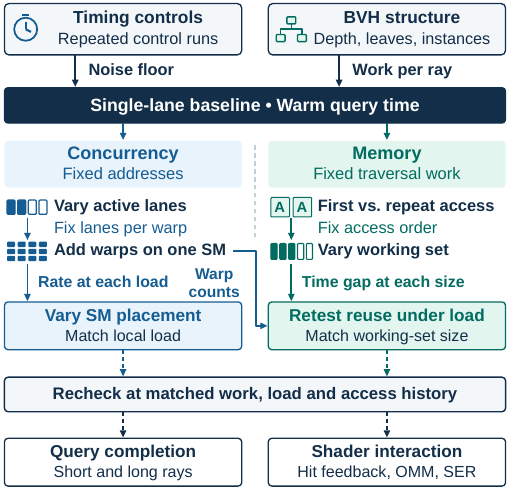}{\textbf{Experimental dependencies.} Solid arrows carry controls between probes. The dashed arrows combine the two branches to test interactions at matched load and access history.}
\lead{Establishing controls}
A change in geometry can split a leaf and add traversal work, so we recheck the BVH layout after each change. Empty windows measure timer overhead. One control interleaves warm single-lane runs in A--B--B--A order to limit drift and takes the median paired difference. Effects within the noise of repeated controls remain unresolved.

\lead{Concurrency}
At fixed addresses, we vary active lanes per warp, then add warps on one SM at a fixed number of active lanes per warp. Each load gives a reference throughput for that SM. We hold target load and total work fixed, move competing work among SMs, and use slowdowns to propose sharing groups. New placements test those groups.

\lead{Memory and interactions}
We hold traversal work per ray fixed and compare first and repeated accesses. To test whether the difference depends on address history, we warm a set of targets and interpose a fixed number of queries to unrelated structures. We vary how many distinct roots these queries visit, then time just one pass over the targets. Repeating that pass could hide the initial cost.

We decode the acceleration structures to check whether the intervening rays reach triangles and repeat the experiment for each class of ray. We then reduce the timed work to a root-only query or an address-table lookup to see whether the effect persists. A final control revisits the targets before timing to test for recovery.

We next vary who requests the data and how many requests overlap. For OMMs, we compare SM loads of the target and a copy against traversal of the target. At a fixed footprint, we retest at warp counts from the concurrency sweep and time a short query alongside a long ray in the same or a different warp. For SER, we compare runs with and without reordering at each live-state size.

\subh{3.3}{Hypothesis-Driven Probing}
We express each explanation of an observation as an executable rule and search for an input on which the rules predict different observable outcomes. We compare the change across the probe pair with each predicted change. If measurement noise obscures the difference between predictions, we retain the alternatives.

\fig{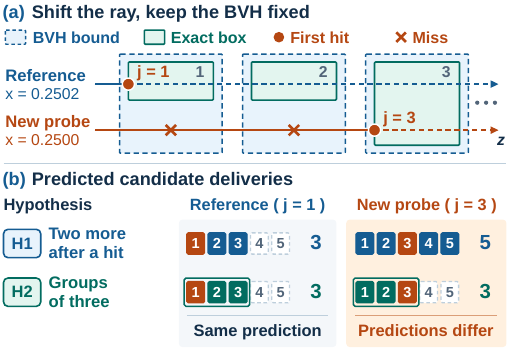}{\textbf{Choosing a probe from model predictions.} Moving the first accepted hit from $j=1$ to $j=3$ separates two delivery policies. Both rows show model predictions.}
Suppose a shader accepts the first candidate and receives three in total (Fig.~5). Delivering two more after a hit (H1) and completing a group of three (H2) both explain the count. Repeating the measurement at the same hit position cannot separate them.

We shift the ray to miss the first two exact boxes while preserving all twelve bounding-box intersections. With the first hit at position three, H1 predicts five deliveries and H2 predicts three. We check primitive IDs and committed distances across hit positions. A count of four at position three would reject both rules. These tests constrain delivery policy but leave physical queue depth undetermined.

\subh{3.4}{Evidence-Based Model Refinement}
\lead{Parameter identification}
We extract a parameter from a probe that isolates its effect and specify the measurement conditions. For example, throughput measured at a given load on one SM does not determine admission capacity. Values left open by documentation and measurements remain assumptions.

\lead{Structural refinement}
With a fixed request stream at the target SM, no choice of private pool capacity lets another SM occupy its entries. A placement-dependent slowdown therefore motivates tests of shared resources. We infer the scope of interference from the slowdown pattern. Shared admission is one hypothesis to test. If hardware slows while the model has spare tickets and ray contexts, we test for interference after admission. 

A revision can hide an alternative explanation. Our early model shared a traversal cache (L0) between two SMs and sent misses to the issuer's L1. When SM A fetched a node first, SM B's warmup hit in L0, leaving B's L1 without a copy. After eviction from L0, B missed in its own L1 on the next read.

Giving each SM a separate traversal domain removed the simulated delay. A shared L0 could yield the same outcome if both SMs always sent misses for a line to the same L1 and the line survived there. We therefore separate two questions. Can B avoid an L1 lookup after A reads a line? When B does need a lookup, which L1 receives it? Table~\ref{tab:homes} derives the predictions for both decisions.

\lead{Consistency checks}
A revision must explain new placements and reproduce earlier low-load measurements. If a previously successful probe fails, we revisit the proposed mechanism. We retest at matched access patterns to check interactions between concurrency and reuse. We do not fit delays to individual applications.

\subh{3.5}{Independent Validation}
Independent validation requires workloads held out from mechanism selection and parameter extraction. With the model frozen, we check outputs, compare per-ray intersection sequences with hardware logs, and compare dispatch times with uninstrumented runs. These checks expose compensating errors such as too many tests at too low a cost.

If a workload prompts a revision, we keep its original score, isolate the error with a new probe, and reuse that workload only for regression tests. The revision requires fresh validation workloads. Section~4 applies these probes to distinguish competing explanations of L40 behavior.

\linespread{1}\selectfont
\sect{4}{Characterizing the NVIDIA L40}
Two rays can report the same hit yet deliver different numbers of candidates to the shader. We use this distinction to organize the L40 experiments that guided SpectraSim. We first trace candidate delivery, then examine how queries contend for resources, which records traversal can reuse, and which reads reach L2. Finally, we measure the cost of changing the order of shading.

\subh{4.1}{Hit Feedback and Candidate Delivery}
Consider the ray query in Fig.~5. When the shader accepted the first candidate, the L40 delivered three in total. If two more candidates always followed a hit, moving the first acceptance to position three would raise the total to five. The count stayed at three. Moving just one position farther raised it to six.

\fig{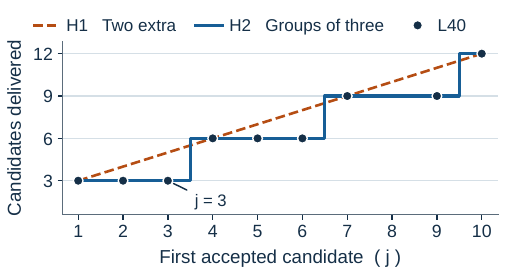}{\textbf{Candidate delivery on the L40.} Lines show the predictions in Fig.~5. Dots mark the nine measured positions. At $j=3$, H1 predicts five deliveries and H2 predicts the observed three.}

We preserved all 12 bounding-box intersections and checked primitive IDs and committed hit distances. All 512 recorded sequences across nine positions followed the staircase in Fig.~6. With the first acceptance at $j$, the shader received $3\lceil j/3\rceil$ candidates. Depending on the hit position within a group, the shader saw two, one, or zero more candidates. This step size leaves physical queue depth open.

A separate ray-tracing pipeline probe exposed a limit of this rule. After a near hit, later intersection shaders saw the reduced $t_{\max}=2.5$ on entry, yet all 16 distant candidates still reached the shader. The log cannot distinguish prior queueing from delayed pruning. A model must allow distant work to survive even after the new hit distance becomes visible.

To measure the work that a near hit can suppress, we used opaque triangles. We extended the search interval of two rays to include 144 distant triangles that both rays missed. The extension cost about 9,637 ticks per query for the ray that missed the near primitive and only 78 for the ray that hit it. A traversal model must capture both the work a hit suppresses and the work that can still reach the shader.

\subh{4.2}{Resource Sharing Across SMs}
To eliminate changes in work due to hit feedback, we used box-dominated queries that all missed in a fixed scene. We fixed the target stream and moved a second copy among SMs. For each placement we subtracted a control that retained input preparation and loop overhead but skipped tracing. We then divided the net concurrent cost by the net solo cost.

\fig{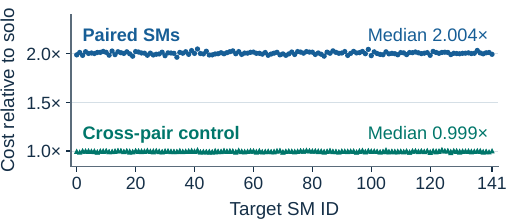}{\textbf{Interference across 142 SMs.} Each point is the median of three cost ratios at one endpoint. The 71 even--odd pairs and 140 pairs two IDs apart yield 422 endpoint comparisons.}

Net cost nearly doubled when SM IDs differed only in the low bit (Fig.~7). It barely changed for IDs two apart. This isolates interference to a pair for Box queries. Either a shared query limit or a bottleneck in box testing could produce this pattern.

We tested this grouping at scale. Activating one SM in each of 71 pairs preserved the per-SM Box rate seen on SM0 alone. Activating all 142 SMs reduced it to $0.504\times$ that rate.

If each SM simply received half its solo throughput, changing its peer’s work would leave that fraction unchanged. We ran 16 full warps on each of SMs 0 and 1, mixed box- and triangle-dominated queries, and swapped the workloads.

\begin{table}[!htb]\centering
\caption{Per-SM query rates with two active SMs}\label{tab:mixed}
\fontsize{8.6}{10.4}\selectfont
\setlength{\tabcolsep}{1pt}
\begin{tabular*}{\linewidth}{@{\extracolsep{\fill}}llrr@{}}
\toprule
\textbf{SM0} & \textbf{SM1} & \textbf{Box rate} & \textbf{Triangle rate}\\
\midrule
\csname @@input\endcsname interference_rows.tex 
\bottomrule
\end{tabular*}\par\vspace{2pt}
\raggedright Median queries per 1,000 timer ticks across five builds. Parentheses give the fraction of the corresponding solo rate (16.73 for Box, 134.29 for Triangle). A dash denotes an absent workload.
\end{table}

With identical workloads, each SM retained about half its solo rate (Table~\ref{tab:mixed}). With different workloads, the two absolute rates converged near 16 queries per thousand ticks. That left Box at 96.7\% of its solo rate and Triangle at just 12.0\%. The asymmetry followed the workload when we swapped SMs. Dividing throughput by the number of active SMs would miss the effect of which workloads run together. Throughput interference alone, however, cannot determine whether the pair shares a traversal cache.

\subh{4.3}{Memory Reuse and the RT Cache Hierarchy}
When one SM warms a BVH line and its partner later traces the same ray, a shorter query can reflect reuse at several levels. We separate where the line remains resident from which L1 serves the next miss. Even on one SM with queries running in sequence, data left by one traversal can change the cost of the next. If only the number of intervening queries matters, 32 such queries should have the same effect regardless of how many distinct roots they visit.

\lead{Equal query counts}
We warm eight target roots for eight passes, then visit 16 other roots twice or 32 other roots once. Both sequences end with the same root-only query. We time one pass over the eight targets, either immediately or after eight recovery passes. The timed rays visit nodes without testing triangles. Each pair uses the same target structures at the same addresses.

\fig{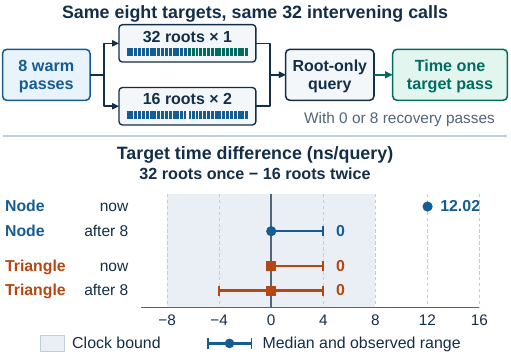}{\textbf{Address reuse on the L40.} Colors in the two sequences distinguish sets of 16 roots. Node and Triangle describe the intervening rays. Points show medians of six paired differences and whiskers span their range. Shading marks the timer quantization bound ($\pm 8.01$ ns/query).}

When intervening rays stopped before triangle tests, visiting 32 distinct roots added 12.02\,ns per target query in all six pairs (Fig.~8). Neither the root-only nor the address-table control showed a resolvable difference. After eight recovery passes the difference also fell within the timing bound. A cost per intervening call would treat these histories identically.

\lead{Primitive accesses}
When intervening rays also tested triangles, the contrast was unresolved both before and after recovery. We built the two sets of structures independently, so differences between sets cannot isolate primitive traffic. We therefore timed rays that reach triangles in a separate sweep of 128 cyclic queries over 1, 32, or 64 roots. Relative to one root, the latter two cases added 48.20 and 52.21\,ns per query. These costs include the nodes visited on the way to the primitives.

\lead{Address placement}
Even the same working-set size can give different results. For eight active slots we compared eight distinct BLAS copies with eight references to one BLAS, subtracting the corresponding address-selection time without tracing in each case. Increasing the reserved pool from 128 to 4,096 slots changed this gap from 546 to 27,091 subgroup ticks. Reservation and address placement changed together. A transition in a footprint sweep alone cannot identify a physical cache capacity.

\lead{Requester identity}
Reuse can also depend on who accessed a given address first. Consider the opacity mask for triangle T in Fig.~1. If reading its address suffices to accelerate the next traversal, an ordinary shader load should warm the mask.

A competing traversal could evict ordinary BVH records as well as masks. We therefore enabled and disabled OMMs on the same bottom-level structure, preserving the opaque hit. Within each repeat we subtracted the disturbance penalty with OMMs disabled from that with OMMs enabled. Under the largest box workload, all 12 repeats showed an additional penalty, with a median of 299.25 subgroup timer ticks.

We then inserted one of three accesses between the disturbance and the timed query. In two cases the SM read either the target mask or an identical copy. In the third, traversal accessed the target. We used the copy as the reference at both disturbance sizes, 2,048 and 8,192 blocks.

We checked all 32 words of the target block by checksum and made the query depend on the load result. Relative to reading the copy, reading the mask on the SM saved a median of zero ticks at both disturbance sizes. Warming it through traversal saved 280.5 and 281.25 subgroup timer ticks, respectively. Predicting reuse therefore requires distinguishing the requester. These measurements leave the cache level responsible for reuse unresolved.

\fig{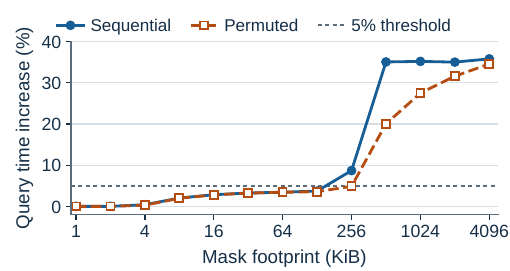}{\textbf{Access order and OMM reuse.} Each point shows the change in median query time over eight repetitions relative to the smallest four-state footprint for that order.}

Even with traversal as the sole requester, order mattered. We looked for three consecutive sizes at least 5\% slower than baseline with at most 2\% drift in an OMM-disabled control. The first qualifying size rose from 256\,KiB to 512\,KiB when we permuted accesses (Fig.~9). Both two- and four-state masks showed this shift. A model based on footprint alone would miss the effect of access history.

\lead{Four-stage blind characterization of the RT cache hierarchy}
Rather than importing unverified cache parameters or guessing address hash bits, we isolate the RT hierarchy through four sequential, control-chained probes in which each stage fixes the boundary for the next (Fig.~10):

\lead{Stage 1 (TPC-shared L0)}
We first hold the working set inside L0 ($N=8$ target lines) and compare self-, TPC-partner-, and cross-TPC warming and eviction across three TPCs (SM pairs 0/1, 20/21, and 50/51). Relative to self-warming, partner warming yields a normalized reuse effect of 0.783--0.800 and partner thrashing yields an eviction effect of 0.701--0.741, whereas a cross-TPC SM yields near-zero eviction (0.000--0.001) and no positive reuse (Fig.~10a). This localizes shared RT L0 state to one TPC pair, though normalized timing ratios are neither direct hit rates nor a physical RT-core count.

\spread{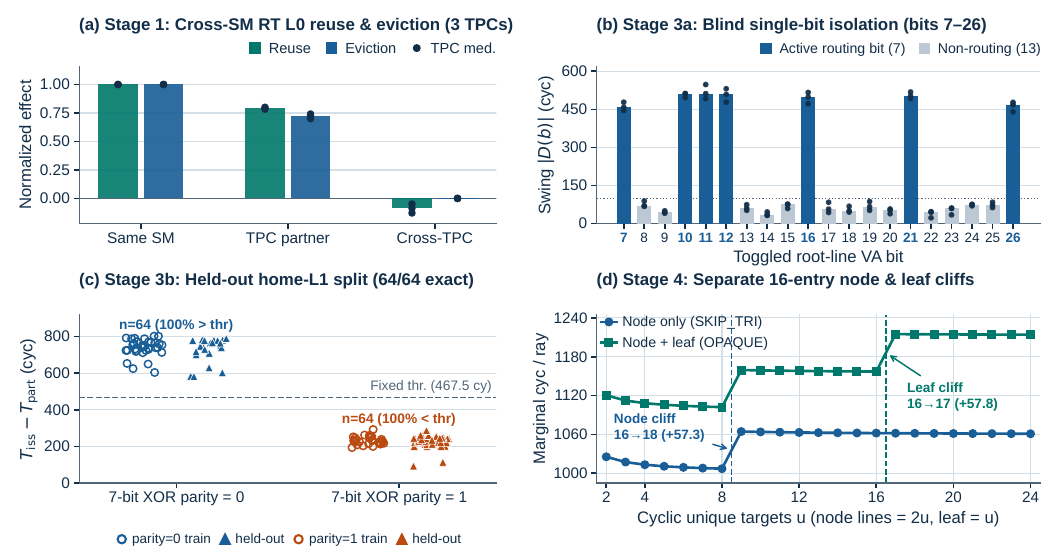}{\textbf{Step-by-step characterization of the L40 RT cache hierarchy.} (a)~Stage~1: normalized reuse and eviction effects at $N=8$ across three TPCs. (b)~Stage~3a: blind single-bit causal sweep across all 20 root-line VA bits 7--26 (three TPCs), showing that only bits \{7, 10, 11, 12, 16, 21, 26\} flip the home L1 ($440$--$548$ cycles vs.\ $<90$ cycles for all other 13 bits). (c)~Stage~3b: held-out validation across 128 random root-line VAs on SM~0/1 ($T_{\mathrm{iss}}-T_{\mathrm{part}}$, fixed SM~0 threshold 467.5 cycles; 64/64 exact). (d)~Stage~4: cyclic footprint sweep on SM~0 isolating the 16$\to$18 node-line cliff ($+57.32$ cycles/ray) and the separate 16$\to$17 leaf-block cliff ($+57.82$ cycles/ray).}

\lead{Stages 2--3 (Dual-L1 access and blind bit-by-bit routing discovery)}
Next, we deliberately overflow L0 while staying within L1 (64 BLASes, 256 unique 128-byte lines) and apply a 512\,KiB shader-load thrash to the issuer's L1, the partner's L1, or both. The two single-L1 latency penalties sum to 1.003--1.018$\times$ the dual-L1 penalty (not direct traffic shares), proving that one issuer's L0 misses split across both L1s in its TPC. To discover \emph{which} address bits govern that split without assuming any prior formula, we construct exact one-line root-miss rays (touching only the 128-byte TLAS root line, so bits 0--6 are intra-line offsets) and \emph{independently toggle every virtual address bit $b \in [7,26]$} across paired placements (toggling bit~7 via 256-byte-aligned bases with \texttt{0x700}/\texttt{0x780} root offsets, and bits $b\ge8$ via $2^b$ strides with parity-neutral non-overlapping offsets). Measuring the directional L1 polarity swing $|D(b)| = |(T_{\mathrm{iss}}-T_{\mathrm{part}})_A - (T_{\mathrm{iss}}-T_{\mathrm{part}})_B|$ reveals a sharp binary separation across all three TPCs (Fig.~10b): \emph{only seven bits}---\{7, 10, 11, 12, 16, 21, 26\}---trigger a 440--548 cycle home-L1 flip, whereas all 13 remaining bits stay at the 22--89 cycle noise floor. Independently, an exhaustive XOR-mask search over bits 7--28 on 64 random training root lines uniquely recovers the exact same seven-bit mask \{7, 10, 11, 12, 16, 21, 26\} and classifies 64/64 held-out lines on every TPC ($r=-0.981$ to $-0.986$); fixing the threshold trained on SM~0 in a separate repeatability run (467.5 cycles) preserves 64/64 across all five remaining TPC/repeat groups (Fig.~10c). Leave-one-bit-out ablation confirms every bit is necessary: dropping an active bit such as bit~26 collapses held-out accuracy to 29--35/64 (near chance), while our inference retains the virtual-to-physical address boundary.

\lead{Stage 4 (Separate 16-entry capacities and victim-matrix replacement)}
To separate node and leaf capacities, we run periodic cyclic sweeps over $u$ unique targets (each touching two node lines---TLAS and BLAS roots---and one leaf line), contrasting \texttt{SKIP\_TRIANGLES} (nodes only) against \texttt{OPAQUE} (nodes plus leaf blocks). Both curves step up together by $+57.32$ cycles/ray at $u=8\to9$ (16$\to$18 node lines; 1,007.12 to 1,064.44), after which \texttt{SKIP\_TRIANGLES} stays flat while \texttt{OPAQUE} takes a second sharp step of $+57.82$ cycles/ray at $u=16\to17$ (16$\to$17 leaf lines; 1,157.06 to 1,214.88, vs.\ $-0.18$ for the control; Fig.~10d), isolating separate 16-entry node and leaf caches. Instance caching remains unresolved: a 32-line instance stream shifts pass-0 latency of a 12-leaf set from 1,269.8 to 1,321.3 cycles/ray on SM~0 while the per-ray median stays at 1,753 cycles, and repeated leaf hits under Ring-NMRU can reset the pointer; we therefore do not fit an instance-buffer capacity. Finally, using the measured $K=16$ capacity, we fill slots 0--15, re-touch one slot $m$, insert one evictor line~16, and individually probe every slot to expose the exact hardware victim. Matching these measured latency matrices against zero-fit simulations over decoded access traces across three TPCs, clockwise Ring-NMRU matches the maximum-latency victim column in 24/30 leaf rows and 15/24 node rows, far ahead of LRU and FIFO (Table~\ref{tab:replacement}).

\begin{table}[!htb]\centering
\caption{L0 victim-column matches across three TPCs}\label{tab:replacement}
\fontsize{8.6}{10.2}\selectfont
\setlength{\tabcolsep}{2pt}
\begin{tabular*}{\linewidth}{@{\extracolsep{\fill}}lrr@{}}
\toprule
\textbf{Candidate policy} & \textbf{Leaf L0 (of 30)} & \textbf{Node L0 (of 24)}\\
\midrule
Ring-NMRU (clockwise) & \textbf{24} & \textbf{15}\\
LRU & 4 & 2\\
FIFO & 1 & 1\\
\bottomrule
\end{tabular*}\par\vspace{2pt}
\raggedright Pooled argmax matches between measured probe-latency matrices and zero-fit policy simulations over exact decoded access traces across SM pairs 0/1, 20/21, and 50/51 (repeatability run).
\end{table}

\subh{4.4}{Tracing RT Traffic to L2}
The timing differences in Section~4.3 leave open how much additional traffic reaches lower cache levels. We traced the same rays with OptiX~\cite{optix} on the L40, keeping the instance hierarchy fixed. Instances referenced either one geometry acceleration structure (GAS) or 64 identical copies at distinct addresses. The tracing program checked for a hit without sampling textures.

\begin{table}[!htb]
\centering
\caption{L40 sector counts by request source}\label{tab:traffic}
\fontsize{8.6}{10.2}\selectfont
\renewcommand{\arraystretch}{1.09}
\setlength{\tabcolsep}{2pt}
\begin{tabular*}{\linewidth}{@{\extracolsep{\fill}}lrrr@{}}
\toprule
\textbf{Operation} & \textbf{Shader TEX} & \textbf{LSU load} & \textbf{L2 from TEX}\\
\midrule
No traversal & 0 & 256 & 64\\
Deep, one GAS & 0 & 16,640 & 29,280\\
Deep, 64 copies & 0 & 16,640 & 1,612,926\\
Shader texture read & 65,536 & 256 & 4,160\\
\bottomrule
\end{tabular*}
\par\vspace{2pt}\raggedright Medians over three processes per row. The first two columns count shader texture and global-load sectors at L1TEX. The last counts L2 read sectors attributed to TEX. Both layouts gave the same no-traversal counts.
\end{table}

The label TEX refers to two different observations in Table~\ref{tab:traffic}. An explicit texture read registered 65,536 sectors at the shader end. Both deep traversals registered zero there and produced identical global-load counts. Yet L2 reads attributed to TEX rose from 29,280 to 1,612,926 sectors. Traversal can thus generate substantial traffic on this path even when the shader issues no texture reads.

To test how ordinary loads interfere with traversal, we ran other warps on the same SM over a hot 4\,KiB array or a 4\,MiB stream. We checked overlap with SM IDs and device timestamps. Time per ray relative to tracing alone was $0.994\times$ and $1.080\times$, respectively. The stream raised L2 reads from 41,959 to 16.23 million sectors relative to the hot array. Median DRAM reads were zero in both mixed runs.

These counters independently establish the TEX source of traversal traffic at L2. Because two L1 routing policies can still produce identical L2 totals, separating per-SM L1 destinations relies on the directional L1 thrashing probes in Section~4.3 alongside the routing model in Section~5.5.

\overviewfigure
\subh{4.5}{The Cost of Shader Execution Reordering}
Reordering shader work can change which memory requests overlap. Regrouping lanes also takes time. To measure how much time a better schedule would have to save, we paired dispatches with SER on and off in a simple hit scene and verified matching outputs. Across two shaders and the tested hint widths from zero to eight bits, median dispatch overhead ranged from 9.52 to 10.16\,$\mu$s.

At a given hint width, lanes can carry different amounts of data across reordering. We varied this live state at two hint widths while holding geometry fixed (Table~\ref{tab:live}).

\begin{table}[!htb]\centering
\caption{Additional dispatch time with SER enabled ($\mu$s)}\label{tab:live}
\fontsize{8.6}{10.4}\selectfont\setlength{\tabcolsep}{1pt}
\begin{tabular*}{\linewidth}{@{\extracolsep{\fill}}rrrrr@{}}
\toprule
\textbf{B/lane} & \textbf{2-bit hint} & \textbf{4-bit hint} & \textbf{Pooled} & \textbf{95\% CI}\\
\midrule
\csname @@input\endcsname ser_rows.tex 
\bottomrule
\end{tabular*}\par\vspace{2pt}
\raggedright Each hint column reports the median of ten paired differences (on minus off) for a $128\times128$ dispatch. The pooled median and bootstrap interval use all 20 pairs at each live-state size.
\end{table}

Increasing live state from 16 to 32 bytes raised the pooled median overhead by 3.65\,$\mu$s. The next 32 bytes added only 0.90\,$\mu$s. Both hint widths showed this change in slope. A fixed charge would miss it, and the dispatch difference includes the effects of scheduling, memory traffic, and shader execution.

This cost matters when the apparent benefit is small. In a separate sweep of dispatch size and loop work under divergent shading, only the largest of 16 configurations ($512\times512$, 4,096 loop iterations) showed an initial speedup. Its estimate of $1.002\times$ had a confidence interval spanning unity. Three follow-up runs at that setting yielded 96 new pairs. The median speedup was $0.991\times$ (95\% CI $[0.986,0.997]$). Regrouping did not consistently pay for itself in this workload.

Hit feedback shapes the request stream. Contention and reuse then determine the cost of serving it. Regrouping can change which accesses overlap at a cost that depends on shader state. Section~5 describes how SpectraSim preserves these dependencies during execution.

\newcommand{\rtcorepicture}{\spread{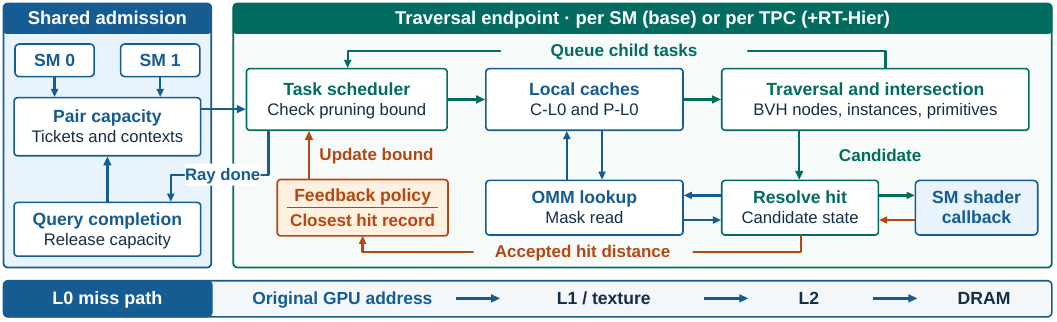}{\textbf{SpectraSim's C++ RT core model.} Two SMs share admission capacity. One local endpoint is shown. The orange path controls when an accepted hit tightens the pruning bound. Blue arrows show the default OMM read path and the release of shared capacity.}}
\linespread{0.965}\selectfont
\sect{5}{SpectraSim Architecture}
Section~4 examined hit feedback, contention, reuse, memory traffic, and shader reordering in isolation. In an application, whether a hit saves a memory access depends on when the feedback takes effect. Memory contention and shader scheduling can themselves change that timing. We designed SpectraSim, a cycle-level simulator for the L40, to capture this dependence between traversal work and execution time.

To preserve this dependence, SpectraSim combines \textbf{trace-driven shader simulation} with \textbf{execution-driven traversal}. Capture preserves native shader paths, input rays, and the GPU-built scene layout. During simulation, traversal generates shader invocations and memory requests on demand. Each shader result can change which tasks remain.

\subh{5.1}{SpectraSim Overview}

Figure~11 shows where SpectraSim draws the boundary between capture and simulation. The frontend extracts shader paths, rays, and a scene snapshot from a Vulkan dispatch. The simulation engine connects an Accel-Sim-based SM~\cite{accel} to a traversal core through a query interface. Both units access the same modeled memory hierarchy.

To replay shader code on demand, the frontend maps paths, lane masks, and addresses from instrumented SPIR-V execution to native SM89 instructions and register operands from the driver binary. We check instruction counts and bindings to account for compiler transformations and predication.

Each ray record links a query to its arguments and the GPU-built BVH. The snapshot preserves original record addresses, so visit order can change while layout stays fixed. A separate uninstrumented run supplies reference timing.

During replay, register dependencies and memory responses determine when the SM can issue a trace instruction. The SM submits the active lanes' rays asynchronously (step~1 in Fig.~11) and can schedule other ready warps. Dispatch, invocation, and query identifiers distinguish repeated traces from one lane.

Traversal can now create new work for the SM. On reaching sphere A in Fig.~1, the core requests an exact intersection test (step~2). Detailed replay matches the query, lane, instance, and primitive to a captured invocation. The SM executes the corresponding instructions with their recorded memory operands. Removing those instructions from the deferred stream ensures that the invocation counts only once.

When the instructions retire, the SM returns the hit distance (step~3). If the result rules out B in time, the SM avoids another test. Otherwise, traversal may request another invocation. The core returns the final result in step~4. The warp can use the results once the required lanes have returned.

The same exchange lets us vary how we time each callback. Charging a measured cost by active group width preserves the dynamic invocation count. Replaying instructions also exposes differences in load dependencies at a given width.

\rtcorepicture

Shader accesses compete with traversal misses for bandwidth. Even with fixed addresses per lane, changing which lanes execute together can change which requests overlap. Figure~11 therefore places SER on the SM side, where regrouped warps issue their own memory requests (Section~5.3).

Since the interface exposes queries and memory requests, we can replace the C++ core with an RTL core via Verilator while retaining the SM and memory models. The RTL adapter preserves backing addresses but can split an eight-child record into two groups of four. This can change request order, so we compare results, candidate sequences, and memory requests by query ID.

Replay begins after acceleration structure construction. A new layout requires a new snapshot, and unseen shader paths require another trace or a functional implementation. For fixed inputs, the work between query issue and completion depends on how the core selects and discards pending tasks.

\subh{5.2}{Modeling the RT Core}
A shader callback in Fig.~11 can affect more than the ray that requested it. If the result prunes a pending task, traversal avoids a fetch and the ray may release its context sooner. Figure~12 shows how SpectraSim links hit feedback to cache accesses and contention across SMs.

Vulkan-Sim 2.0 defers procedural intersection shaders until traversal ends (Table~\ref{tab:models})~\cite{lumi,vulkan}. Invoking them during traversal leaves a timing decision open. In Section~4.1, distant candidates still arrived after a closer hit became visible to the shader. Our core therefore updates the closest hit immediately but lets a separate policy determine when the scheduler adopts it as a pruning bound.

The orange path in Fig.~12 updates the bound after each procedural candidate by default. With the same hit acceptance rule, we can test updates every $b$ deliveries, including $b=3$ for Fig.~6, or defer feedback until query completion.

The order of the update and the fetch matters. If a task’s nearest possible hit lies beyond the bound, the scheduler skips both the read and the test. A later update cannot recover bandwidth already spent on the read.

For requests that survive pruning, reuse depends on more than the address (Section~4.3). To resolve opacity from an OMM mask, the endpoint fetches the cache lines at the GPU address in the captured descriptor and waits for their return.

A shader load and a traversal request can name the same mask address yet have different effects on the next query (Section~4.3). The endpoint therefore retains the record type when issuing a request and uses it to select a local cache and a path for misses (Sections~5.4 and~5.5).

A ray waiting for memory still occupies a context. This is where local delays can affect admission on another SM. Following Fig.~7, we pair SMs whose IDs differ only in the low bit. We model shared admission capacity for this pair. Cache sharing is a separate decision.

Each ray releases its context on completion. Only the last ray in a warp’s query round releases the round’s ticket. Spreading a fixed number of rays across more warps can therefore exhaust tickets sooner.

The measurements identify which SMs interfere. We model that interference at admission. Matching the slowdown for identical workloads would leave the key test in Table~II open. The model must also predict which side slows down more when the workloads differ.

A hit can outlive its traversal context. At step~4 in Fig.~11, rays in one warp may return with different materials. If the shader requests reordering here, the SM must preserve each lane's state while it looks for other lanes likely to follow the same path.

\begin{figure}[!htb]
\centering
\includegraphics[width=\columnwidth]{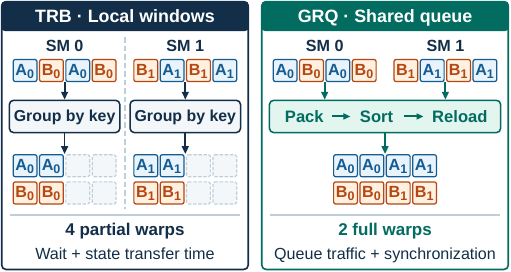}
\caption{\textbf{SER on two SMs.} Each tile represents eight lanes. Letters denote grouping keys, subscripts identify source SMs, and dashed tiles mark idle lanes.}
\label{fig:ser}
\end{figure}

\subh{5.3}{Modeling Shader Execution Reordering}
Section~4.5 showed that SER did not consistently speed up divergent shading and that its cost varied with live state. Pooling work across SMs can bring more compatible lanes together at the cost of exchanging state. Figure~\ref{fig:ser} illustrates the tradeoff with two grouping keys, A and B. Each key combines a shader binding table entry with low-order hint bits.

A local \emph{thread reorder buffer} (TRB) collects warps from one thread block until the window fills, times out, or receives its last warp. Each SM has just 16 lanes per key, so each forms two half-full warps.%
\space
Once the window releases a batch, the model charges a base cost plus $\lceil nB/R\rceil$ cycles to move state for $n$ active lanes at $B$ bytes per lane and $R$ bytes per cycle.

A \emph{global reorder queue} (GRQ) pools lanes across SMs at the same join point and reorder epoch within a dispatch. Together the SMs supply 32 lanes per key, filling two warps. We use driver-generated SM89 code to model record stores, a cooperative radix sort, and reloads. These requests compete for bandwidth with other traffic. Queue atomics and barriers in the sort can further delay shading.

Both models rebuild active masks and replay each lane's native path and addresses on the SM. This lets us test whether faster shading offsets the cost of regrouping. The dispatch differences in Table~\ref{tab:live} alone cannot establish the TRB bandwidth or the L40's queue organization.

\subh{5.4}{Modeling the RT Core's L0 Caches}
Reordering changes which lanes run together, and pruning changes which records they need. How much traffic reaches the memory hierarchy depends on whether rays can reuse a resident line or share a fetch in progress. Section~4.3 showed that query counts alone miss the effects of address history and requester identity. SpectraSim therefore tracks both resident data and outstanding requests at each traversal endpoint.

In Fig.~12, C-L0 holds internal nodes and P-L0 holds primitives. Our baseline assigns private caches per source SM and scene snapshot to preserve controlled regression comparisons. Guided by Section~4.3, SpectraSim also implements an opt-in RT-hierarchy configuration (\emph{+RT-Hier}) that shares L0 residency across paired SMs within a TPC while preserving per-SM request attribution and completion routing, sizes P-L0 to 16 lines (2\,KiB) to match C-L0, and replaces lines with clockwise Ring-NMRU. Because instance caching remains unresolved, instance-record handling stays configurable (bypass or C-L0).

This choice directly controls L1 lookup counts. Suppose SM~A has fetched a line and its TPC partner SM~B reads the same line. Under a shared L0, B avoids an L1 lookup while the line remains resident; under private L0s, B still queries L1 even if that lookup hits. In a 71-TPC micro-replay check, enabling TPC-shared L0 halves C-L0 misses and L1 node lookups from 142 to 71. Whether in-flight miss coalescing also spans both SMs remains an explicit modeling assumption.

\spread{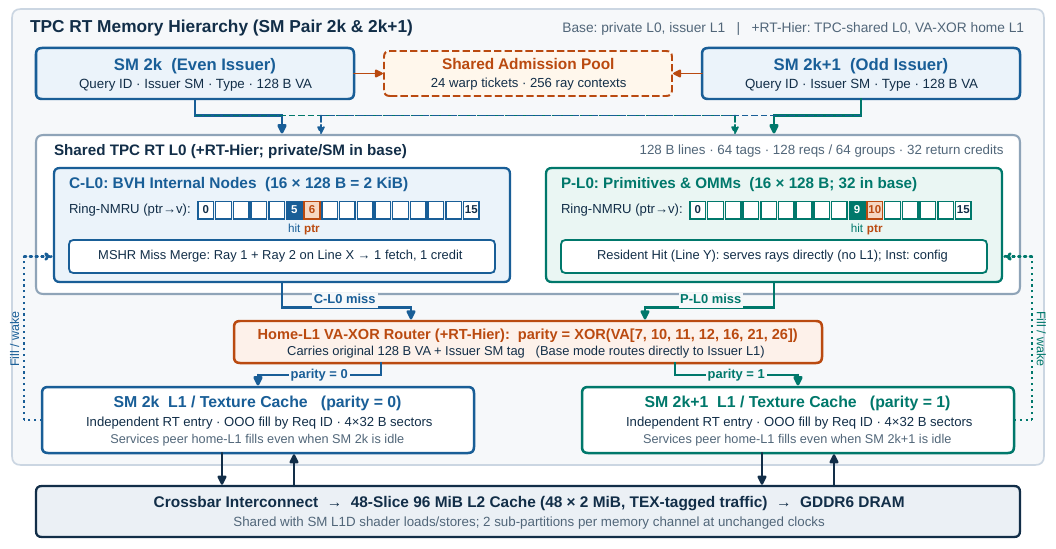}{\textbf{TPC RT memory-hierarchy architecture in SpectraSim.} Paired SMs share the admission pool and, under \emph{+RT-Hier}, the 16-entry C-L0 and P-L0 caches (clockwise Ring-NMRU replacement, MSHR miss coalescing, and return credits). L0 misses pass through the 7-bit VA-XOR home-L1 router (or directly to the issuer L1 in base mode) to the even or odd SM's L1/texture cache, which services peer home-L1 fills even when idle before forwarding misses to the 48-slice 96\,MiB L2 and DRAM.}

In Fig.~14, the first ray to miss on node line X leaves a fetch outstanding. A second ray arriving before the reply joins the group waiting for X. A later ray can use the line directly while it remains resident, as illustrated for primitive line Y. Both cases save a downstream request. Only a resident hit avoids waiting for the fill.

Merging requests saves fetches, but each waiting ray still needs a record. We bound the number of requests separately from the number of distinct line groups. A request joining a group consumes only a request entry. Issuing a miss also reserves a return credit. If all potential victims are in use, the fill waits and retains its credit, which can delay unrelated misses.

\begin{table}[!htb]
\centering
\caption{Local cache configuration per endpoint}
\label{tab:local}
\fontsize{8.2}{9.8}\selectfont
\renewcommand{\arraystretch}{1.1}
\setlength{\tabcolsep}{1.2pt}
\begin{tabular*}{\linewidth}{@{\extracolsep{\fill}}lrr@{}}
\toprule
\textbf{Model parameter} & \textbf{C-L0} & \textbf{P-L0}\\
\midrule
Sharing (base / +RT-Hier) & SM / TPC & SM / TPC\\
Lines $\times$ 128\,B (base / +RT-Hier) & 16 / 16 & 32 / 16\\
Replacement (base / +RT-Hier) & LRU / Ring-NMRU & LRU / Ring-NMRU\\
Tag entries & 64 & 64\\
Pending reqs / line groups & 128 / 64 & 128 / 64\\
Return credits & 32 & 32\\
Miss destination & L1/texture & L1/texture\\
\bottomrule
\end{tabular*}
\par\vspace{2pt}
\raggedright The baseline preserves frozen suite comparisons; \emph{+RT-Hier} adopts the TPC sharing, 16-entry capacities, and Ring-NMRU replacement identified in Section~4.3.
\end{table}

By default, OMM masks enter P-L0. A traversal can thus warm a mask locally, whereas an ordinary shader load cannot fill P-L0. Holding mask addresses and contents fixed, we can route reads through C-L0 or bypass both caches and start at L1 or L2. These alternatives let us test which path accounts for the effects of both requester and access order.

Table~\ref{tab:local} lists the baseline and +RT-Hier parameters. We can vary each capacity independently or bypass both caches while replaying the same queries at their original GPU addresses. Figure~8 provides a stronger test than matching a single change in a footprint curve. A model must explain both the penalty for touching more distinct roots under node pressure and its disappearance after recovery.

\subh{5.5}{Serving Traversal Misses}
Suppose X in Fig.~14 holds a BVH node. The ray waiting for X cannot select a child until it reads that node. Another ray may already have its next record in L1. Returning data in issue order would make the second traversal wait for the first, even though neither ray needs the other's result.

Section~4.4 showed that traversal generates TEX traffic at L2 even without shader texture reads. We give traversal its own entry into the texture cache in Accel-Sim~\cite{accel}. SpectraSim reuses the cache tags and downstream request queue, submitting 128-byte reads at the original GPU addresses. Misses contend with other traffic for the interconnect, L2, and DRAM. Modeling the texture cache separately from the L1 data cache for ordinary loads is a simulator assumption.

Our baseline routes each miss to the L1 of the issuing SM. Guided by Section~4.3, the \emph{+RT-Hier} configuration also implements per-line address routing: the XOR parity of virtual address bits \{7, 10, 11, 12, 16, 21, 26\} selects the even or odd home SM within the TPC while preserving request attribution and returning completions to the issuing SM. Even when the partner SM holds no active warps, the simulator clocks its load-store path to service peer home-L1 fills without inflating idle shader cycles.

Return to the example in Section~3.4. A reads a cold line X, then B reads X. After eviction from L0 alone, B reads X again. The first and last rows of Table~\ref{tab:homes} both predict an L1 hit on the reread. Only the first requires an L1 lookup on B's initial read. Section~4.3 supports the last row, and SpectraSim implements both the first row (baseline) and the last row (+RT-Hier) for controlled ablation.

\begin{table}[!htb]
\centering
\caption{Predicted L1 accesses by SM B after SM A reads X}
\label{tab:homes}
\fontsize{8.6}{10.3}\selectfont
\renewcommand{\arraystretch}{1.10}
\setlength{\tabcolsep}{1.5pt}
\begin{tabular*}{\linewidth}{@{\extracolsep{\fill}}llll@{}}
\toprule
\textbf{L0} & \textbf{L1 selection} & \textbf{First read} & \textbf{After L0 eviction}\\
\midrule
Private & Issuer & B miss & B hit\\
Shared & Issuer & No lookup & B miss\\
Private & Address & A hit & A hit\\
Shared & Address & No lookup & A hit\\
\bottomrule
\end{tabular*}
\par\vspace{2pt}\raggedright
A and B identify the two L1 caches. X maps to A under address routing. Each read completes before the next begins, and L1 copies persist. The first row is the baseline; the last row matches Section~4.3 (+RT-Hier).
\end{table}

\fig{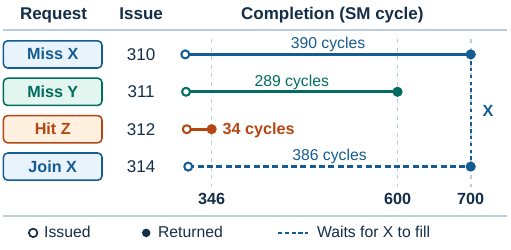}{\textbf{Independent completion of traversal reads.} Selected requests from a SpectraSim unit test with controlled fill times. X, Y, and Z denote distinct cache lines. The second read of X joins its outstanding miss. Times are simulated SM cycles.}

The original texture path delivers results in order at the selected L1. We retain this ordering for shader requests and return traversal data by request ID. A resident hit completes after the configured hit latency. On a miss, the cache tracks the individual fill and wakes its waiters when all four 32-byte sectors have arrived.

In Fig.~15, X and Y occupy both fill slots in the test configuration. A subsequent hit on Z returns in 34 simulated cycles. Y releases its slot at cycle 600. Only the two reads of X must wait until cycle 700. A ray whose data are ready can thus resume traversal and potentially report a hit early enough to suppress a fetch that has yet to issue.

\newcommand{\etable}{\centering\fontsize{8.6}{10.2}\selectfont\setlength{\tabcolsep}{1.5pt}\renewcommand{\arraystretch}{1.1}}
\newcommand{\efig}[2]{\begin{figure}[!htb]\centering\includegraphics[width=\linewidth]{SpectraSim_Fig#1.pdf}\caption{#2}\label{ev:#1}\end{figure}}

\sect{6}{Evaluation}
In Section~2, two executions produced identical images yet differed by nearly a third in the number of intersection shader invocations. We return to that example to identify which traversal decisions can produce the gap. We then ask how accurately SpectraSim predicts dispatch time and whether it can distinguish the faster of two implementations of the same program.

\subh{6.1}{Experimental Setup}
A single ray can enter a shader repeatedly. We measure work per ray and elapsed time per dispatch separately to retain this distinction. Instrumented runs record the invocation sequences. Separate uninstrumented runs supply reference times. Both comparisons start from a built scene and exclude acceleration structure construction.

\begin{table}[!htb]\etable
\caption{Execution paths and comparison boundaries}\label{tab:systems}
\begin{tabular*}{\linewidth}{@{\extracolsep{\fill}}lll@{}}
\toprule
\textbf{System} & \textbf{Execution path} & \textbf{Primary measure}\\
\midrule
NVIDIA L40 & Native Vulkan & Calls, GPU time\\
Vulkan-Sim 2.0 & PTX, original & Sequences, time\\
Vulkan-Sim 2.0 & PTX, scaled & Sequences, time\\
SpectraSim & Native SASS + RTU & 7-scene LumiBench\\
SpectraSim & Service table & Suite timing\\
SpectraSim & Instruction replay & Callback cost\\
SpectraSim & Verilator & RTL completions\\
\bottomrule
\end{tabular*}
\end{table}

For the common LumiBench workloads~\cite{lumi}, we use Vulkan-Sim 2.0 from upstream revision \texttt{dc742fa} with Mesa \texttt{b8f3e39} (which builds host-side BVHs via Embree~\cite{embree}), build compatibility changes, and an offscreen launcher. Alongside the original configuration, we scale the processor count, memory partitions, cache geometry, latencies, and clocks toward the L40. This tests whether changing the machine configuration removes work and timing discrepancies. Both configurations retain the same traversal implementation.

Our in-house SpectraBench suite covers 21 scenes in seven groups. A scene can contribute multiple rendering passes or feature settings. Of 48 configurations, 46 have absolute dispatch times. D03 supplies only a ratio between SER settings. Earlier evaluations on this suite informed development. We report these results separately from the seven public LumiBench scenes and the material streaming tests.

\begin{table}[!htb]\etable
\caption{Workloads and units of comparison}\label{tab:workloads}
\begin{tabular*}{\linewidth}{@{\extracolsep{\fill}}llr@{}}
\toprule
\textbf{Set} & \textbf{Workload} & \textbf{Coverage}\\
\midrule
LumiBench & WKND sequence audit & 4,096 rays\\
LumiBench E2E & 7 scenes $\times$ $64^2$/$128^2$/$256^2$ & 21 points\\
\midrule
A & Coherence and tree depth & 3 dispatches\\
B & Opacity micromaps & 6\\
C & Cluster acceleration structures & 9\\
D & Shader execution reordering & 4 + 1 pair\\
E & Updated scene snapshots & 9\\
F & Neural shading & 5\\
G & Multipass rendering & 10\\
\midrule
Streaming & Tiled and layered geometry & 4 settings\\
Callbacks & Material access and program cost & 24 + 2 pairs\\
RTL & Captured inputs & 12 settings\\
\bottomrule
\end{tabular*}
\end{table}

For the suite, we use a frozen build with independently measured shader service costs indexed by active group width. We simulate each dispatch twice, retaining L2 contents and clearing local and first-level caches between runs. We compare the second dispatch with the warm L40 reference and weight each configuration equally. TRB and GRQ use the same hardware targets. We evaluate instruction-level callbacks separately.

\subh{6.2}{Public Vulkan Applications: Work and End-to-End Timing}
We render the first WKND frame with the camera and seed fixed, 487 spheres, one sample per pixel, and a one-bounce limit. Each of the $64\times64$ pixels issues one primary ray. Every hit exhausts the bounce budget and returns black. Even two rays that hit different spheres can therefore agree in color.

We compare ordered instance IDs at intersection shader entry, matching rays by pixel. Three L40 processes produce identical lists. In both Vulkan-Sim configurations, logging the IDs preserves the simulated cycle count, instruction count, and output image. SpectraSim traverses the captured hierarchy with the captured rays and logs each instance before invoking a functional sphere callback. A separate check reconstructs color from hit status and ray direction.

\efig{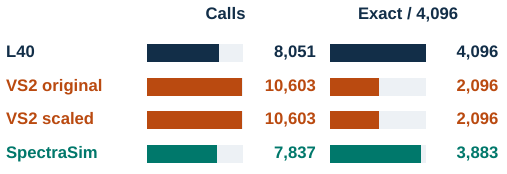}{\textbf{Work behind the same WKND image.} The left column counts intersection calls. The right counts pixels whose entire sequence of instance IDs matches the L40. Both Vulkan-Sim (VS2) configurations use the same traversal policy. SpectraSim uses near-first traversal with feedback after each candidate.}

All paths agree on every RGB8 pixel, with 3,606 hits and 490 misses. The two Vulkan-Sim configurations produce identical lists for all 4,096 rays. They issue 10,603 calls, 31.7\% more than the 8,051 on the L40, and match the hardware sequence for 2,096 rays. SpectraSim issues 7,837 calls, 2.66\% fewer than the L40, and matches 3,883 sequences and every final instance ID (Fig.~16).

We hold the GPU-built BVH and near-first order fixed and defer hit feedback until traversal ends. This change adds 2,766 calls. The resulting counts match Vulkan-Sim on all 4,096 rays, yet the instance sequences agree on only 2,938. Feedback timing alone can reproduce the per-ray counts on this layout, leaving the visit order undetermined.

\efig{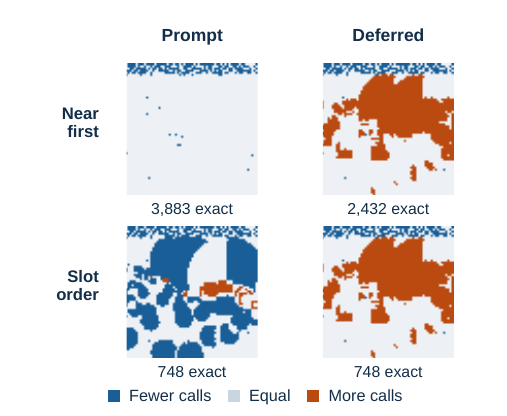}{\textbf{Where predictions diverge.} Each pixel shows the sign of the SpectraSim call-count difference relative to the L40. The number below each map requires an exact ordered match of instance IDs.}

Equal totals still conceal different execution orders. With deferred feedback both policies make 10,603 calls, yet their ordered lists match the L40 on 2,432 and 748 pixels, respectively (Fig.~17). Near-first traversal with prompt feedback matches 3,883 lists. Of the remaining rays, 212 lack one call and one lacks two.

\lead{End-to-end timing and simulation speed across seven scenes}
To evaluate full dispatch timing and host simulation speed on public Vulkan applications, we compare the NVIDIA L40, Vulkan-Sim 2.0 (original and L40-scaled), and SpectraSim (48-slice 96\,MiB L2, base and +RT-Hier) across seven LumiBench scenes---five pure-triangle scenes, the mixed triangle-plus-sphere CornellBoxLucy, and the 487-BLAS procedural WKND---at $64^2$, $128^2$, and $256^2$ (1\,spp, 1\,bounce). On the two procedural scenes, SpectraSim executes native \texttt{.rint} SM89 SASS and per-lane sphere loads in closed loop on the source warp, computing verdicts and $t_{\max}$ tightening from input sphere parameters with zero L40 answer leakage, and charges procedural callback handoff calibrated independently across all 32 active widths on a synthetic L40 microbenchmark via the same native-replay subtraction protocol used for any-hit callbacks (zero scene-specific tuning). Every run passes with zero failures and 100\% per-ray hit/miss agreement against the L40 (up to 65,536 of 65,536 rays).

\begin{figure}[!htb]\centering\includegraphics[width=\linewidth]{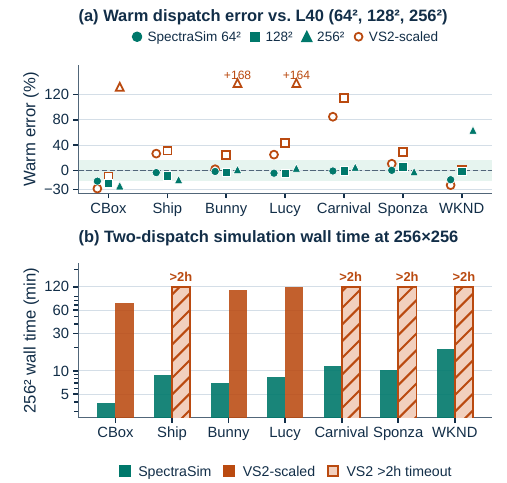}\caption{\textbf{End-to-end LumiBench validation.} (a)~Warm dispatch error relative to the L40 across seven scenes and three resolutions (shaded band: $\pm15\%$; shape encodes resolution). (b)~Two-dispatch simulation host wall time at $256\times256$ (log scale); hatched bars hit the 2-hour timeout.}\label{ev:lumi}\end{figure}

\begin{table}[!htb]\etable
\caption{Warm end-to-end timing and $256^2$ host wall time on LumiBench}\label{tab:lumibench}
\fontsize{8.1}{9.6}\selectfont\setlength{\tabcolsep}{1.2pt}
\begin{tabular*}{\linewidth}{@{\extracolsep{\fill}}lrrrrr@{}}
\toprule
\textbf{Scene} & \textbf{L40 $256^2$} & \multicolumn{2}{c}{\textbf{Warm err. ($64^2$/$128^2$/$256^2$)}} & \multicolumn{2}{c}{\textbf{$256^2$ wall (min)}}\\
\cmidrule(lr){3-4}\cmidrule(lr){5-6}
 & ($\mu$s) & \textbf{VS2-sc} & \textbf{SpectraSim} & \textbf{VS2-sc} & \textbf{SS}\\
\midrule
CornellBox & 16.02 & $-29$/$-9$/$+132$ & $-17$/$-20$/$-24$ & 75.1 & 3.8\\
Ship & 23.10 & $+26$/$+31$/--- & $-4$/$-8$/$-14$ & $>$120 & 9.0\\
Bunny & 17.94 & $+2$/$+25$/$+168$ & $-2$/$-3$/$+2$ & 108.1 & 7.1\\
Lucy & 18.26 & $+25$/$+43$/$+164$ & $-4$/$-4$/$+4$ & 117.7 & 8.4\\
Carnival & 21.02 & $+85$/$+114$/--- & $-1$/$-1$/$+5$ & $>$120 & 11.6\\
Sponza & 19.71 & $+10$/$+29$/--- & $+0$/$+5$/$-2$ & $>$120 & 10.4\\
WKND & 23.22 & $-23$/$+0$/--- & $-15$/$-1$/$+64$ & $>$120 & 18.8\\
\midrule
\multicolumn{2}{l}{6 non-WKND MAPE} & 59.51\% & \textbf{6.72\%} & \multicolumn{2}{r}{Base: 6.99\%}\\
\multicolumn{2}{l}{All 7 scenes MAPE} & 53.89\% & \textbf{9.54\%} & \multicolumn{2}{r}{Base: 9.07\%}\\
\bottomrule
\end{tabular*}
\par\vspace{2pt}\raggedright Signed warm errors in percent against L40 warm timestamps at 2,490\,MHz; SpectraSim column shows +RT-Hier (Base MAPE noted in footer; WKND base is $-15$/$-14$/$+36\%$). VS2-Original yields 332.04\% (6-scene, 17/18 completed) and 322.53\% (7-scene, 20/21) warm MAPE. Four VS2-scaled $256^2$ two-dispatch runs exceed the 7,200\,s (120\,min) timeout; VS2-sc MAPEs average over its completed runs (15/18 and 17/21).
\end{table}

Figure~\ref{ev:lumi} and Table~\ref{tab:lumibench} summarize warm timing accuracy across all 21 scene--resolution points and two-dispatch host wall time at $256^2$. Across the six non-WKND scenes (18 warm points), SpectraSim (+RT-Hier) achieves 6.72\% warm MAPE (3.98\% median; 6.99\% for base), tracking Sponza, Carnival, Bunny, and CornellBoxLucy within $-4.5\%$ to $+5.5\%$ at all three resolutions; enabling +RT-Hier also narrows Ship $256^2$ error from $-22.33\%$ to $-14.36\%$. Underprediction on the lightest scene, CornellBox ($-17\%$ to $-24\%$ on a 15--16\,$\mu$s dispatch), reflects an independently measured $\sim$2.5k-cycle empty-dispatch floor gap plus low \texttt{rchit} native basic-block coverage (3.3\%). Including WKND brings overall seven-scene warm MAPE to 9.54\% (4.21\% median; 9.07\% base, 3.75\% median), with WKND reaching $-14.71\%$ at $64^2$ and $-0.99\%$ at $128^2$; overprediction at $256^2$ ($+63.71\%$; $+35.99\%$ base) at $\sim$14.4 warps/SM exposes unmodeled multi-warp overlap of procedural callback handoffs when calibrated from single-warp probes. By contrast, original and L40-scaled Vulkan-Sim 2.0 exhibit 332.04\% and 59.51\% warm MAPE on the six scenes, and four of seven L40-scaled $256^2$ warm runs exceed the two-hour timeout, whereas SpectraSim completes every $256^2$ two-dispatch run in 3.8--18.8 minutes on the same server (6--20$\times$ faster, including one-time initialization in both simulators).

\subh{6.3}{Dispatch Timing and Material Streaming}
Even when a model performs the right work, waiting and overlap can change completion time. Figure~19 compares all 46 timed configurations under TRB with the L40. The mean absolute percentage error (MAPE) is 10.68\%, with 43 configurations below 20\% absolute error. The mean signed error of $-7.83\%$ indicates a tendency to underpredict time.

\efig{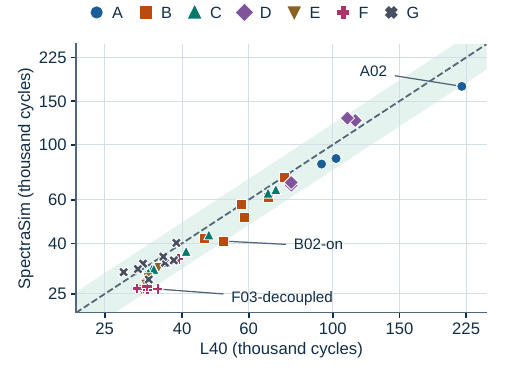}{\textbf{Warm dispatches on SpectraBench.} Each point represents one configuration, colored by the groups in Table~\ref{tab:workloads}. The dashed diagonal indicates equality on logarithmic axes. Labels identify the three points outside the $\pm20\%$ band.}

\begin{table}[!htb]\etable
\caption{Warm dispatch errors on the known suite}\label{tab:accuracy}
\begin{tabular*}{\linewidth}{@{\extracolsep{\fill}}lrrrrr@{}}
\toprule
\textbf{Group} & \textbf{Count} & \textbf{MAPE} & \textbf{Median} & \textbf{Max.} & \textbf{Bias}\\
\midrule
A & 3 & 15.25 & 13.71 & 21.51 & $-15.25$\\
B & 6 & 8.71 & 8.98 & 20.42 & $-8.58$\\
C & 9 & 6.82 & 6.57 & 9.37 & $-6.82$\\
D & 4 & 11.83 & 10.47 & 17.22 & $+1.36$\\
E & 9 & 14.29 & 14.64 & 17.89 & $-14.29$\\
F & 5 & 17.20 & 16.95 & 24.14 & $-17.20$\\
G & 10 & 6.98 & 7.95 & 12.47 & $+0.77$\\
\midrule
All, TRB & 46 & 10.68 & 9.46 & 24.14 & $-7.83$\\
All, GRQ & 46 & 10.86 & 9.89 & 24.14 & $-9.16$\\
\bottomrule
\end{tabular*}
\par\vspace{2pt}\raggedright Errors in percent. A--G use TRB. Median and maximum use absolute errors. Bias is the mean signed error relative to hardware.
\end{table}

The largest errors occur in A02, B02 with OMM, and F03 with decoupled shading. All three are underestimates. Switching to GRQ increases Pearson correlation from 0.973 to 0.991 while slightly increasing MAPE to 10.86\% (Table~\ref{tab:accuracy}). High correlation across workloads leaves open how well each route predicts a change within one workload.

Across all 48 configurations, primitive and instance identifiers agree in 102,966 of 102,988 ray comparisons. C02, E02, G02, and G03 account for 3, 6, 1, and 12 discrepancies. We retain the affected configurations in the main result. Restricting timing to the 38 configurations with complete identifier agreement gives 11.03\% MAPE for TRB and 11.26\% for GRQ.

Two further tests concentrate material reads after traversal. Tiled reuses one BLAS across 64 instances. Layered places four groups of stacked triangles in one BLAS. Each of 32,768 rays reads 16 bytes per round, hit or miss. At 64 rounds the shader reads 32\,MiB. At 224 rounds for Tiled and 256 for Layered, the data exceed the 96\,MiB L2.

\efig{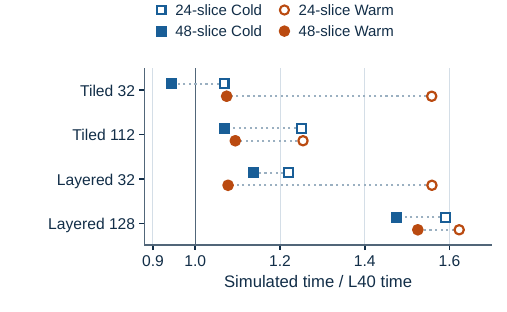}{\textbf{Material streaming after traversal (24- vs. 48-slice 96\,MiB L2).} Labels give layout and material footprint in MiB. Open symbols show the frozen 24-slice baseline; filled symbols show the 48-slice ($48\times2$\,MiB) topology at unchanged clocks. Values above one indicate overprediction.}

We replay these tests with a second frozen build that revises the mapping of native instructions and dependencies. Each source warp forms one thread block. The simulator retains L2 between dispatches. On the L40, two disjoint 128\,MiB eviction passes precede cold timing and four repetitions precede warm timing. Both the programs and the simulator build differ between Figs.~19 and~20, so the comparison cannot isolate a working-set effect.

All 262,144 result checks pass. Under the frozen 24-slice L2 baseline ($24\times4$\,MiB), cold and warm MAPE are 28.24\% and 49.85\%, with both warm 32\,MiB runs overpredicting by about 56\% despite zero simulated L2 misses. Diagnostic sensitivity checks show that raising L2 service rate alone leaves the 32\,MiB error intact ($+56.1\%$--$+56.4\%$), whereas increasing sub-partitions per memory channel from one to two---forming a 48-slice ($48\times2$\,MiB) topology at unchanged 96\,MiB capacity and clocks---drops warm errors to $+7.40\%$ (Tiled 32), $+7.73\%$ (Layered 32), and $+9.44\%$ (Tiled 112), lowering four-point warm MAPE to 19.28\% (18.46\% cold; Fig.~20). Re-running the full 46-point controlled suite under this 48-slice L2 preserves 10.68\% TRB and 10.87\% GRQ MAPE and all 596/596 $\ge25\%$ pairwise orderings. Beyond the 96\,MiB L2 cliff, Layered 128 (99.85\% L2 miss rate) retains $+52.53\%$ overprediction, attributable to uncalibrated upstream Accel-Sim DRAM bank indexing and 16-entry L1D miss-queue depth; the physical L2 slice count itself remains a diagnostic topology assumption.

\subh{6.4}{Impact of Microarchitectural Choices}
Section~4.2 identified which SMs interfere. How much an application pays for that placement depends on how many rays it keeps in flight. We place two four-warp blocks carrying 256 rays on SMs 0 and 1, then move the second block to SM 2 or 3. With additional launch timing terms disabled, the two cross-pair controls take identical cycles at all five capacity settings.

\efig{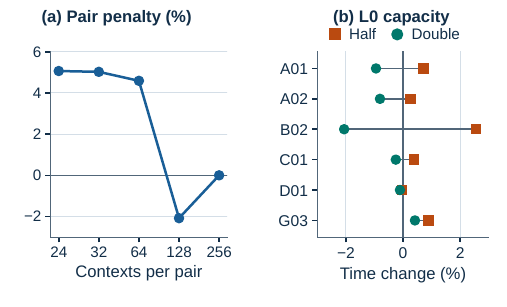}{\textbf{Sensitivity in the C++ model.} (a) Time on SMs 0 and 1 relative to SMs 0 and 2, minus one. (b) Warm time change when both L0 capacities are halved or doubled from 2 and 4\,KiB. B02 and D01 enable the feature, C01 uses CLAS, and G03 uses global illumination.}

With 256 contexts per pair, both placements take 24,287 cycles. At 128 contexts, same-pair placement finishes 2.08\% sooner. At 64 it takes 4.59\% longer (Fig.~21a). The preferred placement changes even with the sharing scope fixed. These are simulated capacity changes. The hardware throughput probe in Fig.~7 does not measure these penalties.

Capacity also affects which requests overlap. Increasing C-L0 and P-L0 from 1 and 2\,KiB to 4 and 8\,KiB cuts combined local misses in B02 from 7,643 to 2,006. Dispatch time falls only from 41,911 to 40,023 cycles. Doubling the default capacities in the G03 global illumination pass reduces misses but adds 167 cycles (Fig.~21b). Across the end-to-end LumiBench sweep (Table~\ref{tab:lumibench}), enabling the TPC-shared L0 and address-routed L1 path from Table~\ref{tab:homes} (+RT-Hier) cuts Ship $256^2$ error from $-22.33\%$ to $-14.36\%$ and lowers six-scene warm MAPE from 6.99\% to 6.72\%.

The path taken by a read can change whether a feature appears worth enabling. We define speedup as time with the feature off divided by time with it on. The L40 gains $1.117\times$ from OMM in B02. The default P-L0 path predicts $1.409\times$, whereas starting at L2 predicts $0.835\times$. The latter would recommend disabling OMM.

\efig{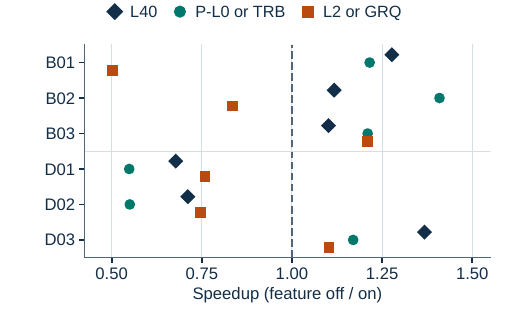}{\textbf{Predicted benefits of OMM and SER.} For B workloads we vary the path of OMM reads. For D workloads we vary the scope of reordering. The vertical line marks equal times. D03 has a separately measured ratio.}

Reordering slows both D01 and D02 on hardware (Fig.~22). GRQ comes closer than TRB to both measured ratios. On D03 the L40 instead achieves $1.368\times$, compared with $1.170\times$ for TRB and $1.103\times$ for GRQ. A wider scope does not improve every prediction. Nor do these ratios identify a unique hardware queue.

\subh{6.5}{Predicting Which Design Wins}
Large differences across scenes can dominate correlation. Both routes order all 596 pairs separated by at least 25\% in hardware time correctly. For gaps below 10\%, only 163 of 239 orderings agree. These pairs reuse the same observations and include unrelated programs. We therefore examine changes within a scene.

We selected 11 same-scene pairs after examining the frozen table, covering OMM, cluster acceleration structures, SER, and traversal after scene updates. Both routes agree with hardware on the order of the ten pairs that differ at the recorded precision. One pair ties. Two update comparisons differ by less than 1.3\% and lack uncertainty estimates, limiting their value for choosing an update policy.

To expose a cost that the service table omits, we change material accesses at fixed active width, geometry, and depth. Two geometry modes, six widths, and two depths give 24 pairs. The width-based table predicts a tie in every pair. The L40 slows down in all 24. Instruction replay predicts every increase but underestimates each one, with a mean absolute error of 143 cycles in the increment.

On this regular grid, a post hoc predictor using the median measured increment at the other five widths in each geometry and depth achieves 101 cycles of mean absolute error. It requires measurements of the same material change. To see what replay can predict without these examples, we vary the callback program and the number of invocations together.

\efig{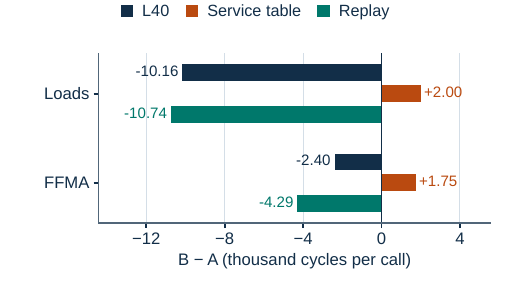}{\textbf{More candidates, cheaper callbacks.} Negative differences favor B. The service table charges for the extra callbacks in B. Instruction replay also accounts for the shorter bodies. L40 values are medians of three process differences.}

A ray crosses two triangle layers in A and four in B. The shader ignores every candidate. In the memory test, each callback on 19 lanes drops from 96 dependent loads to two. In the arithmetic test, each callback on eight lanes drops from 512 dependent fused multiply-adds to two. We subtract a no-trace control within each process and compare time per trace call.

The table selects A in both tests. The L40 and instruction replay select B (Fig.~23). Replay predicts a saving of 4,290 cycles for arithmetic against 2,396 on hardware. Choosing the right winner still leaves a substantial error in the margin. All nine combinations of local cache capacity and admission limits preserve each timing difference. The single-warp probes occupy at most one ticket.

\subh{6.6}{Simulation Cost and RTL Co-Simulation}
On a dual-socket Hygon C86-3G 7360 server, median elapsed time is about 26 seconds per run across 46 configurations on each route (Table~\ref{tab:cost}). This includes initialization and both dispatches. Peak memory reaches 19.85\,GiB on C02.

\begin{table}[!htb]\etable
\caption{CPU cost of replay}\label{tab:cost}
\begin{tabular*}{\linewidth}{@{\extracolsep{\fill}}lrr@{}}
\toprule
\textbf{One process} & \textbf{Median time} & \textbf{Median peak RSS}\\
\midrule
TRB & 26.32 s & 1.39 GiB\\
GRQ & 25.86 s & 1.36 GiB\\
\midrule
\textbf{Eight inputs} & \textbf{Batch time} & \textbf{Throughput}\\
\midrule
1 worker & 234.56 s & $1.00\times$\\
4 workers & 68.00 s & $3.45\times$\\
8 workers & 53.44 s & $4.39\times$\\
\bottomrule
\end{tabular*}
\end{table}

We replayed eight inputs from all seven groups with one, four, then eight processes and repeated in reverse order. All 48 runs reproduced both cycle counts. The slowest input limits scaling as batch time falls from 234.56 to 53.44 seconds.

With the host fixed, we replace the C++ core with RTL and vary only issue width from one to two pipes per operation type. Both widths match C++ on discrete outputs and hit distances for all 817 completions across 12 configurations. Barycentric coordinates differ by at most $6\times10^{-8}$.

\begin{table}[!htb]\etable
\caption{Selected dispatches with matched RTL builds}\label{tab:rtl}
\begin{tabular*}{\linewidth}{@{\extracolsep{\fill}}lrrr@{}}
\toprule
\textbf{Input} & \textbf{C++} & \textbf{1 pipe} & \textbf{2 pipes}\\
\midrule
OMM & 26,459 & 25,486 & 25,485\\
Native any-hit & 26,535 & 25,581 & 25,580\\
Deep tree & 72,450 & 74,823 & 74,823\\
Eight warps & 24,443 & 26,662 & 26,662\\
Paired eight warps & 24,287 & 27,936 & 27,936\\
\bottomrule
\end{tabular*}
\par\vspace{2pt}\raggedright Simulated cycles. The first two rows are the only configurations among twelve whose duration changes with RTL issue width.
\end{table}

Widening saves no cycles in ten configurations and one cycle each in the other two (Table~\ref{tab:rtl}). To exercise both pipes concurrently, two synthetic sources alternate submissions for 48 rays, drain the burst, and issue a final warm pair. Both designs read the same ten addresses. A controlled responder returns each read after a fixed delay.

\efig{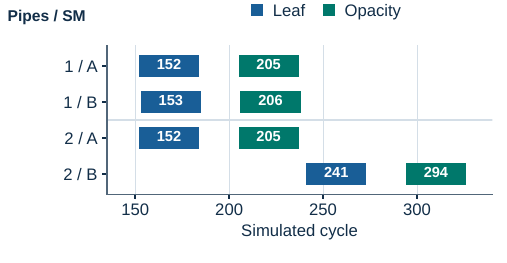}{\textbf{Read overlap in the RTL test.} Each bar begins at the labeled issue cycle and spans the programmed 32-cycle delay. A and B denote the two SM sources. The first six reads coincide across widths and are omitted.}

At a 32-cycle fill delay, the wider design shifts the second source's leaf read from cycle 153 to cycle 241, losing overlap between the sources (Fig.~24). Total time rises from 859 to 924 cycles. In this RTL example, greater issue capacity and identical read volume coexist with a longer execution because the requests overlap less.

\sect{7}{Related Work}

\subh{7.1}{Inferring GPU Microarchitecture}

Microbenchmarking and disassembly have long been used to uncover commercial GPU internals. Wong et al. revealed early GPU pipeline and cache structures~\cite{wong}, Mei and Chu dissected GPU memory hierarchies~\cite{mei}, and Abdelkhalik et al.~\cite{abdelkhalik} and Luo et al.~\cite{luo} characterized Ampere and Hopper instruction and memory behavior. Huerta et al. translated modern GPU core measurements into a cycle-level timing model that captures compiler--hardware interactions~\cite{huerta}. On fixed-function graphics hardware, VR-Pipe uses silicon microbenchmarks to characterize pipeline units and refine simulation models~\cite{vrpipe}. Hardware ray tracing~\cite{burgess,ada} adds a new observability gap: shader instructions bracket a query, yet between them traversal visits multiple nodes and prunes others dynamically in response to a hit.

We use competing model predictions to choose the next controlled probe across that interval. Moving the first accepted hit separates grouped delivery from a fixed post-hit tail. Likewise, cross-SM interference identifies contending SM pairs (Table~\ref{tab:mixed}), while our four-stage blind probe chain separately isolates TPC-shared 16-entry L0 caches, all seven home-L1 routing bits, and clockwise Ring-NMRU replacement without assuming unverified rules (Section~4.3, Table~\ref{tab:homes}).

\subh{7.2}{Simulating Graphics, Compute, and Ray-Tracing Execution}

GPGPU-Sim established cycle-level GPU simulation~\cite{gpgpusim}, and Accel-Sim preserves compiler decisions through native instruction replay validated against hardware counters~\cite{accel}. For graphics, Emerald modeled rasterization pipelines within SoC simulation~\cite{emerald}, DTexL explored decoupled rasterization for texture locality~\cite{dtexl}, and CRISP coupled Vulkan graphics shaders with compute simulation~\cite{crisp}. For ray tracing, Vulkan-Sim couples programmable shaders with a dedicated traversal unit~\cite{vulkan}, LumiBench provides public workloads including procedural intersection in WKND~\cite{lumi}, and production frameworks such as OptiX~\cite{optix} and Embree~\cite{embree} anchor GPU and CPU traversal and BVH construction. Arches lets researchers compose cores, caches, and fixed-function units to explore custom ray-tracing architectures~\cite{arches}.

Unlike simulators that rebuild software BVHs or defer procedural intersection until traversal ends, SpectraSim preserves the GPU-built acceleration structure layout and captured native SM89 shader paths while letting traversal invoke intersection and material callbacks on demand alongside OMM and SER timing. We can thus vary feedback timing and cache organization independently and verify both per-ray work and end-to-end dispatch time.

\subh{7.3}{Hardware Ray-Tracing Architectures, Traversal, and Reordering}

Dedicated ray-tracing hardware spans a rich lineage, from the programmable RPU~\cite{rpu} and multicore TRaX~\cite{trax} to T\&I Engine~\cite{tiengine}, RayCore~\cite{raycore}, STRaTA~\cite{strata}, and Dual Streaming~\cite{dualstream}, all targeting the memory-bandwidth and locality challenges of incoherent rays. On the traversal and hierarchy side, Aila and Laine analyzed GPU traversal efficiency~\cite{ailalaine}, Karras introduced massively parallel BVH construction~\cite{karras}, and Ylitie et al.~\cite{ylitie} and Vaidyanathan et al.~\cite{shortstack} developed compressed wide BVHs and short-stack traversal (surveyed by Meister et al.~\cite{bvhsurvey}).

To curb redundant fetches and divergence, Liu et al. predict likely intersections from ray similarity~\cite{predict} and Aila and Karras queue rays by treelet~\cite{treelet}. For shading, Laine et al. decoupled path tracing with wavefront queues~\cite{wavefront}, while Meister et al. showed that faster traversal may fail to repay ray-sorting overhead~\cite{meister}. Ada's SER lets shaders request regrouping dynamically~\cite{ada,ser}. SpectraSim evaluates these traversal, caching, and shading tradeoffs in one closed loop: Section~6.2 shows that equal callback totals can hide divergent per-ray histories, and Sections~4.5 and~6.4 quantify how live-state movement trades off against wider warp regrouping.

\sect{8}{Conclusion}

Two ray-tracing executions can produce identical images yet respond differently to the same architectural change. To predict that difference, we introduced a reverse-engineering framework in which a timing model guides each experiment. Earlier measurements supply the controls for inputs that distinguish competing mechanisms. On the L40, these probes revealed grouped candidate delivery after a hit, asymmetric interference within SM pairs, TPC-shared 16-entry L0 caches with Ring-NMRU replacement, 7-bit virtual-address XOR dual-L1 routing, and reuse that depends on which unit accessed the data first.

SpectraSim executes traversal on the GPU-built BVH. Traversal determines when a shader runs, and a hit returned by that shader can prune pending work. Across seven public LumiBench scenes and three resolutions, SpectraSim achieves 100\% per-ray hit/miss agreement, 6.72\% warm dispatch-time MAPE on the six non-WKND scenes (9.54\% across all seven, 9.07\% base), and a 6--20$\times$ simulation speedup at $256^2$ over L40-scaled Vulkan-Sim 2.0. When shorter callbacks came at the cost of more invocations, a width-based service table favored fewer calls in both tests. Replaying the instructions reversed both decisions and selected the faster design on the L40 each time.

Memory-hierarchy geometry also governs end-to-end timing. Modeling 48-slice 96\,MiB L2 partitioning ($48\times2$\,MiB) reduces warm material-streaming errors at 32--112\,MiB from $+25\%$--$+56\%$ to 7.40\%--9.44\%, lowering four-point warm MAPE to 19.28\% while preserving 10.68\% MAPE on the 46-point controlled suite. Clear boundaries remain for future work: beyond the 96\,MiB L2 cliff at 128\,MiB ($+52.53\%$), timing reflects uncalibrated upstream Accel-Sim DRAM bank mapping and L1D miss-queue depth; multi-warp concurrency overlap of procedural callback handoffs at high occupancy (e.g., WKND $256^2$) awaits dedicated modeling; and physical instance-record caching remains unresolved.

\begingroup
\makeatletter\renewcommand{\section}[2]{\par\vspace{3pt}\noindent\textbf{References}\par}\makeatother

\endgroup

\end{document}